\documentclass[12pt,letterpaper]{article}

\makeatletter
\@ifundefined{iflatexml}{\newif\iflatexml}{}
\makeatother

\usepackage[letterpaper,margin=1in]{geometry}
\usepackage[T1]{fontenc}
\usepackage{amsmath,amssymb}
\usepackage{newtxtext,newtxmath}
\usepackage{graphicx}
\iflatexml
\else
  \usepackage{tikz}
\fi
\usepackage{caption}
\usepackage[super,nomove]{cite}
\usepackage[mathlines]{lineno}
\usepackage[hidelinks]{hyperref}
\iflatexml
  \newenvironment{pdfwidepage}{\par}{\par}
  \newcommand{\devicehbnwidth}{2.4cm}
  \newcommand{\deviceferrowidth}{2.2cm}
\else
  \usepackage{pdflscape}
  \newenvironment{pdfwidepage}{\begin{landscape}}{\end{landscape}}
  \newcommand{\devicehbnwidth}{3.3cm}
  \newcommand{\deviceferrowidth}{3.0cm}
\fi
\usepackage{tabularx}
\usepackage{array}

\newif\ifshowflags
\showflagstrue
\newif\ifwithsm
\withsmtrue

\makeatletter
\renewcommand\@biblabel[1]{#1.}
\makeatother

\DeclareCaptionLabelSeparator{natbar}{\ \textbar\ }
\iflatexml
\else
  \makeatletter
  \renewcommand\section{\@startsection{section}{1}{\z@}%
    {\medskipamount}{\smallskipamount}%
    {\normalfont\normalsize\bfseries}}
  \renewcommand\subsection{\@startsection{subsection}{2}{\z@}%
    {\smallskipamount}{0.15ex}%
    {\normalfont\normalsize\bfseries}}
  \renewcommand\paragraph{\@startsection{paragraph}{4}{\z@}%
    {\smallskipamount}{-1em}%
    {\normalfont\normalsize\bfseries}}
  \makeatother
\fi
\newcommand{\scihead}[1]{\section*{#1}\nopagebreak}
\newcommand{\smhead}[1]{\section*{#1}\nopagebreak}
\newcommand{\smsub}[1]{\subsection*{#1}\nopagebreak}
\makeatletter
\g@addto@macro\@floatboxreset{\linespread{1}\selectfont}
\makeatother
\iflatexml
\else
  \renewenvironment{abstract}{\par\noindent\bfseries}{\par}
\fi
\newcommand{\nend}[1]{\paragraph*{#1}}
\newcounter{svideo}

\newcommand{\nedstart}{\par\setcounter{figure}{0}\renewcommand{\theHfigure}{ed.\arabic{figure}}
  \setcounter{table}{0}\renewcommand{\theHtable}{ed.\arabic{table}}
  \captionsetup[figure]{name=Extended Data Fig.}
  \captionsetup[table]{name=Extended Data Table, labelsep=natbar, labelfont=bf, font=small,
    justification=justified, singlelinecheck=false}}
\newcommand{\nsistart}{\clearpage\linespread{1}\selectfont
  \setcounter{figure}{0}\renewcommand{\theHfigure}{si.\arabic{figure}}
  \setcounter{table}{0}\renewcommand{\theHtable}{si.\arabic{table}}
  \captionsetup[figure]{name=Supplementary Fig.}\captionsetup[table]{name=Supplementary Table}
  \begin{center}{\Large\bfseries Supplementary Information for:\par}\medskip
  {\large Observation of superlubric sliding ferroelectricity\par}\end{center}\par}

\newcommand{\MoS}{MoS\textsubscript{2}}
\newcommand{\SiN}{Si\textsubscript{3}N\textsubscript{4}}
\newcommand{\dvp}{\ensuremath{\Delta V_\mathrm{P}}}
\newcommand{\dA}{\ensuremath{\Delta A}}
\newcommand{\Vg}{\ensuremath{V}}
\newcommand{\VB}{\ensuremath{V_\mathrm{B}}}
\newcommand{\Rxx}{\ensuremath{R_\mathrm{xx}}}
\newcommand{\um}{\textmu m}
\newcommand{\degr}{\ensuremath{^\circ}}
\iflatexml
  \newcommand{\panelabove}[3]{%
    \vtop{%
      \hbox{\sffamily\bfseries\small #1}%
      \nointerlineskip
      \hbox{\includegraphics[width=#2]{#3}}%
    }%
  }
  \newcommand{\npanel}[2]{%
    \vtop{%
      \hbox{\sffamily\bfseries\small #1}%
      \nointerlineskip
      \hbox{\includegraphics{#2}}%
    }%
  }
\else
  \newcommand{\panelabove}[3]{\begin{tikzpicture}[baseline=(img.north)]
      \node[inner sep=0pt, anchor=north west] (img) at (0,0) {\includegraphics[width=#2]{#3}};
      \node[anchor=south west, inner sep=1.5pt, font=\sffamily\bfseries\small] at (img.north west) {#1};
    \end{tikzpicture}}
  \newcommand{\npanel}[2]{\begin{tikzpicture}[baseline=(img.north)]
      \node[inner sep=0pt, anchor=north west] (img) at (0,0) {\includegraphics{#2}};
      \node[anchor=north west, inner sep=1.5pt, fill=white, fill opacity=0.85, text opacity=1,
            font=\sffamily\bfseries\small] at (img.north west) {#1};
    \end{tikzpicture}}
\fi
\newcommand{\pagefig}[2]{\includegraphics[width=\textwidth,height=0.75\textheight,keepaspectratio]{#1}}
\newcommand{\widefig}[1]{\makebox[\textwidth][c]{\resizebox{\ifdim\width>\textwidth\textwidth\else\width\fi}{!}{#1}}}

\newcommand{\wRatioShort}{3.4}

\title{Observation of superlubric sliding ferroelectricity}
\author{%
Zhen Yang$^{1,*}$, Lopa Bhatt$^{1,2,*}$, Lewis Holland$^{1,*}$,
Jing Huang$^{3}$, Kihong Lee$^{4}$, Kenji Watanabe$^{5}$,
Takashi Taniguchi$^{6}$,
Kin Fai Mak$^{1,2,4,7}$, Jie Shan$^{1,2,4,7}$,
Daniel Bennett$^{3}$, David A. Muller$^{1,2}$,
Kenji Yasuda$^{1,\dagger}$}
\date{}

\newcommand{\authoraffiliations}{%
  \medskip
  {\small
  $^{1}$School of Applied and Engineering Physics,
  Cornell University, Ithaca, NY 14853, USA.

  $^{2}$Kavli Institute at Cornell for Nanoscale Science,
  Cornell University, Ithaca, NY 14853, USA.

  $^{3}$School of Electrical and Electronic Engineering,
  Nanyang Technological University, Singapore 639798, Singapore.

  $^{4}$Department of Physics,
  Cornell University, Ithaca, NY 14853, USA.

  $^{5}$Research Center for Electronic and Optical Materials,
  National Institute for Materials Science,
  Tsukuba 305-0044, Japan.

  $^{6}$Research Center for Materials Nanoarchitectonics (MANA),
  National Institute for Materials Science,
  Tsukuba 305-0044, Japan.

  $^{7}$Max Planck Institute for the Structure and Dynamics of Matter,
  Hamburg, Germany.
  }\par
  \medskip
  $^*$These authors contributed equally.

  $^\dagger$Corresponding author.
  Email: kenji.yasuda@cornell.edu
}
\iflatexml
\else
  \makeatletter
  \renewcommand{\@maketitle}{%
    \begin{center}
    {\LARGE\bfseries \@title\par}
    \bigskip
    \@author\par
    \authoraffiliations
    \end{center}
  }
  \makeatother
\fi

\begin{document}

\maketitle

\iflatexml
  \begin{center}
  \authoraffiliations
  \end{center}
\fi

\bigskip
\begin{abstract}
The relative arrangement of atomic layers provides a powerful means of controlling both mechanical and electrical properties of van der Waals heterostructures. Strongly incommensurate interfaces can exhibit structural superlubricity\cite{hod_structural_2018,hirano_atomistic_1990,dienwiebel2004superlubricity,liu2012observation,song_robust_2018,liao2022ultralow}, dramatically reducing the energy barrier to sliding. At commensurate interfaces, by contrast, interlayer interaction can generate sliding ferroelectricity, in which polarization is switched by sliding \cite{li2017binary,yasuda2021stacking,viznerstern2021interfacial,woods2021charge,wang2022interfacial,weston2022interfacial,ko2023operando,wu2021sliding,viznerstern2025sliding}. Whether these seemingly incompatible phenomena can coexist remains an open question \cite{yang2025superlubric,huang2026hybrid}. Here we experimentally demonstrate superlubric sliding ferroelectricity in \MoS/hBN/\MoS\ heterostructures, in which a monolayer hBN spacer creates incommensurate interfaces between two aligned \MoS\ layers. We establish room-temperature ferroelectric switching using operando transmission electron microscopy and Kelvin probe force microscopy, and demonstrate memory operation in a ferroelectric field-effect transistor. Despite the substantially increased separation between the \MoS\ layers, the heterostructure retains roughly one-quarter of the polarization-induced interlayer potential of bilayer \MoS. We further find an order-of-magnitude reduction in both the stacking-energy barrier and the switching energy. Unexpectedly, rotating the hBN spacer by 180$^\circ$ reverses the polarization direction for a given \MoS\ stacking order, demonstrating that hBN plays a central role in generating polarization. This reveals a polarization mechanism fundamentally different from that of conventional sliding ferroelectrics. Our findings establish strongly incommensurate interfaces as a new design space for engineering electronic functionalities in van der Waals heterostructures, beyond the paradigm of long-wavelength moiré engineering.
\end{abstract}

\bigskip

\noindent
Long-wavelength moiré superlattices have established atomic registry as a powerful degree of freedom for engineering electronic states in van der Waals heterostructures. When two atomically thin crystals have slightly mismatched lattices, their local stacking order varies slowly across the interface \cite{bistritzer_moire_2011}, creating periodic electronic landscapes that can host correlated insulating states, superconductivity, and topological phenomena \cite{andrei_marvels_2021,mak_semiconductor_2022,nuckolls_microscopic_2024,li_fractional_2026}. A contrasting regime emerges at strongly mismatched interfaces, where local atomic registry varies substantially between neighboring unit cells. Such rapid variations in atomic registry can dramatically modify the mechanical properties of van der Waals interfaces, offering a distinct opportunity in interface engineering.

One remarkable consequence of interfacial incommensurability is structural superlubricity, a phenomenon extensively studied in the field of tribology \cite{hod_structural_2018,hirano_atomistic_1990,dienwiebel2004superlubricity,liu2012observation,song_robust_2018,liao2022ultralow,wang_colloquium_2024,yeo2025polytype,roy2026switching,raab_sliding_2026}. At commensurate interfaces, the energy barriers experienced by individual atoms add coherently, producing a finite barrier to interlayer sliding. Meanwhile, at incommensurate interfaces, these contributions can largely cancel, suppressing the corrugation of the interlayer energy landscape and thereby leading to ultralow friction. Structural superlubricity has been widely investigated as a means of achieving ultralow friction, but its potential as a design principle for electronic functionalities remains largely unexplored.

\begin{figure}[p]
\centering
\pagefig{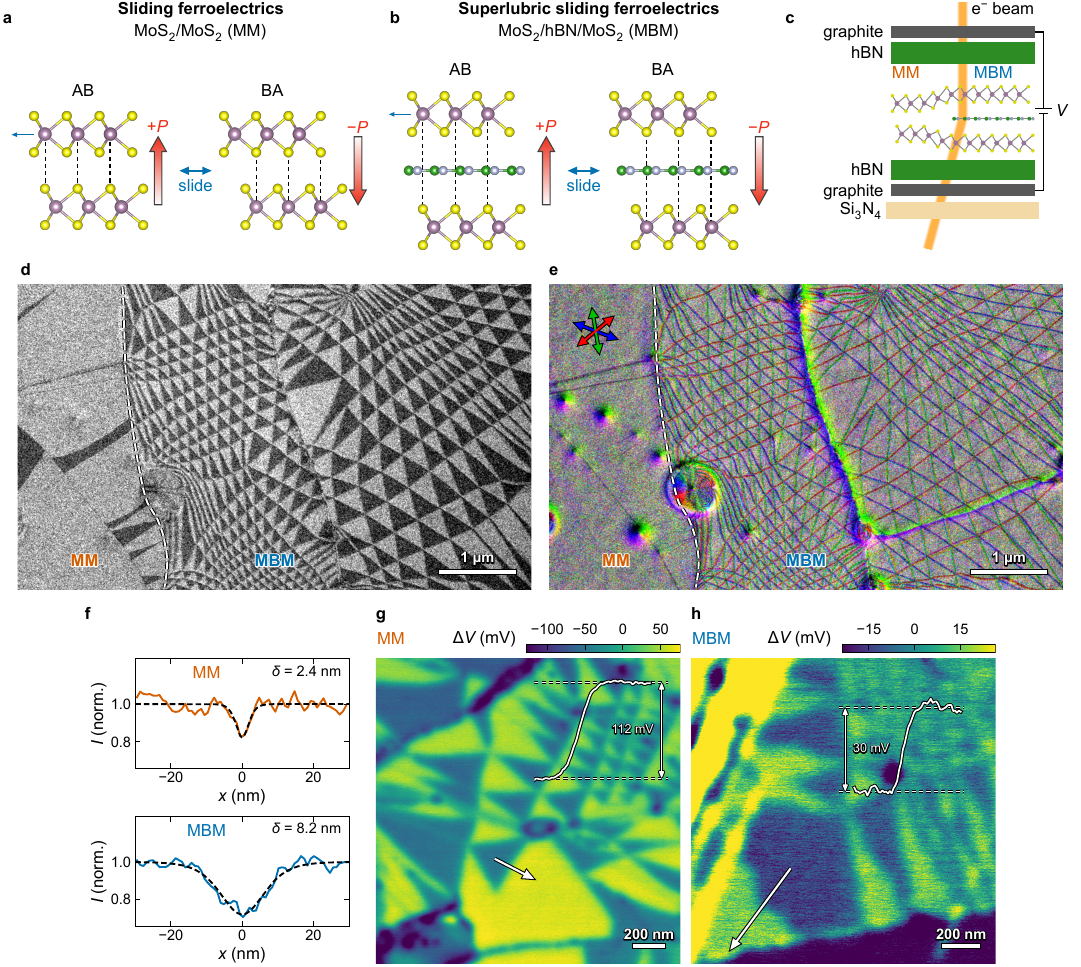}{abcdefgh}
\caption{\textbf{Structural and electrical characterizations of  MoS\textsubscript{2}/hBN/MoS\textsubscript{2}.} 
\textbf{a},\textbf{b}, Schematic of AB and BA stacking orders of parallel-stacked \MoS/\MoS\ (MM) and \MoS/hBN/\MoS{} (MBM), as well as their switching via interlayer sliding (blue arrows). \textbf{c}, TEM device schematics. MM and MBM are sandwiched between hBN dielectrics (T2 and T3 have both top and bottom hBN, T1 only has top hBN) and graphite electrodes on a \SiN\ membrane. We applied voltage \Vg{} between the electrodes to see the change in the domain structure in Figs.~\ref{fig:2} and~\ref{fig:3}. 
\textbf{d}, First-order, $(\bar{1}010)$, DF-TEM image of device T1 taken at a finite tilt angle at $\Vg=0$\,V. 
\textbf{e}, Second-order DF-TEM image constructed from three Bragg reflections of the type $(\bar{2}110)$ (red, green, blue) taken at $\Vg=0$\,V.
\textbf{f}, Normalized intensity profiles for MM (top) and MBM (bottom) and the fits with $I(x)=c_0+c_1\tanh^2(x/\delta)$ (dashed lines), giving the domain-wall width $\delta$ (Supplementary Note 3). Both selected domain walls are within 10\degr{} of the shear orientation.
\textbf{g},\textbf{h}, Kelvin probe surface-potential maps of MM (\textbf{g}) and MBM (\textbf{h}); insets, surface potential profiles along the arrows.
}
\label{fig:1}
\end{figure}

Sliding ferroelectricity provides an intriguing platform for exploring this possibility \cite{li2017binary,yasuda2021stacking,viznerstern2021interfacial,woods2021charge,wang2022interfacial,weston2022interfacial,ko2023operando,wu2021sliding,viznerstern2025sliding}. In parallel-stacked bilayer transition metal dichalcogenides (TMDs) such as molybdenum disulfide (\MoS{}), the two lowest-energy stacking orders are AB and BA (Fig.~\ref{fig:1}a) \cite{weston2020atomic}. In the AB stacking, metal atoms in the upper layer lie above chalcogen atoms in the lower layer, whereas BA has the inverse arrangement. These stackings break mirror symmetry across the interface, generating interlayer charge transfer and opposite out-of-plane polarizations for AB and BA stackings\cite{li2017binary,wang2022interfacial,weston2022interfacial}. An external out-of-plane electric field favors one polarization state over the other, driving polarization reversal through interlayer sliding. This mechanism enables atomically thin ferroelectrics with nanosecond switching and ultrahigh endurance, making sliding ferroelectrics promising candidates for nonvolatile memory applications \cite{yasuda2024ultrafast,bian2024developing}. However, the same interlayer interactions that generate polarization impose a finite stacking-energy barrier that resists sliding between the two polar states, creating a bottleneck for ultralow-power switching. Therefore, a central challenge is to reduce this barrier while preserving substantial ferroelectric polarization.

Recent theoretical studies have proposed addressing this challenge by inserting a monolayer hexagonal boron nitride (hBN) between two parallel-stacked \MoS{} layers (Fig.~\ref{fig:1}b) \cite{yang2025superlubric,huang2026hybrid}. The large lattice mismatch between \MoS{} (3.16\,\AA) and hBN (2.50\,\AA) leads to substantial variations in local atomic registry between neighboring unit cells even when the layers are rotationally aligned, giving rise to strongly incommensurate interfaces that exhibit structural superlubricity\cite{liao2022ultralow}. Meanwhile, the AB and BA stacking orders of the outer \MoS{} layers break mirror symmetry and are predicted to generate stacking-dependent out-of-plane polarizations that can be switched through lateral sliding. Following ref.~\citen{yang2025superlubric}, we refer to sliding ferroelectricity with a substantially reduced stacking-energy barrier due to interfacial incommensurability as superlubric sliding ferroelectricity. Although conceptually elegant, these calculations were performed based on artificially created commensurate supercells constructed by straining the hBN layer relative to \MoS{}\cite{yang2025superlubric,huang2026hybrid}. Whether ferroelectric polarization survives at strongly incommensurate interfaces beyond the commensurate-supercell approximation remains an open question.

Here, using a multiprobe approach, we experimentally demonstrate superlubric sliding ferroelectricity in \MoS{}/hBN/\MoS{} (MBM) heterostructures. Despite the increased separation between the \MoS{} layers, MBM retains 27\% of the polarization-induced interlayer potential of bilayer \MoS{} and exhibits electric-field-driven ferroelectric switching at room temperature. The order-of-magnitude reduction in the stacking-energy barrier and ferroelectric switching energy highlights the potential of superlubric sliding ferroelectrics for low-energy memory operation. Surprisingly, rotating the hBN spacer by 180$^\circ$ reverses the polarization direction for a given \MoS{} stacking order, revealing that hBN actively participates in generating polarization rather than acting as a simple spacer. The introduction of hBN thus alters not only the energetics of ferroelectric switching but also the physical origin of polarization. Our findings establish strongly incommensurate interfaces and their orientation as powerful design parameters for novel electronic states in van der Waals heterostructures.

\begin{figure}[htbp]
\centering
\widefig{\includegraphics{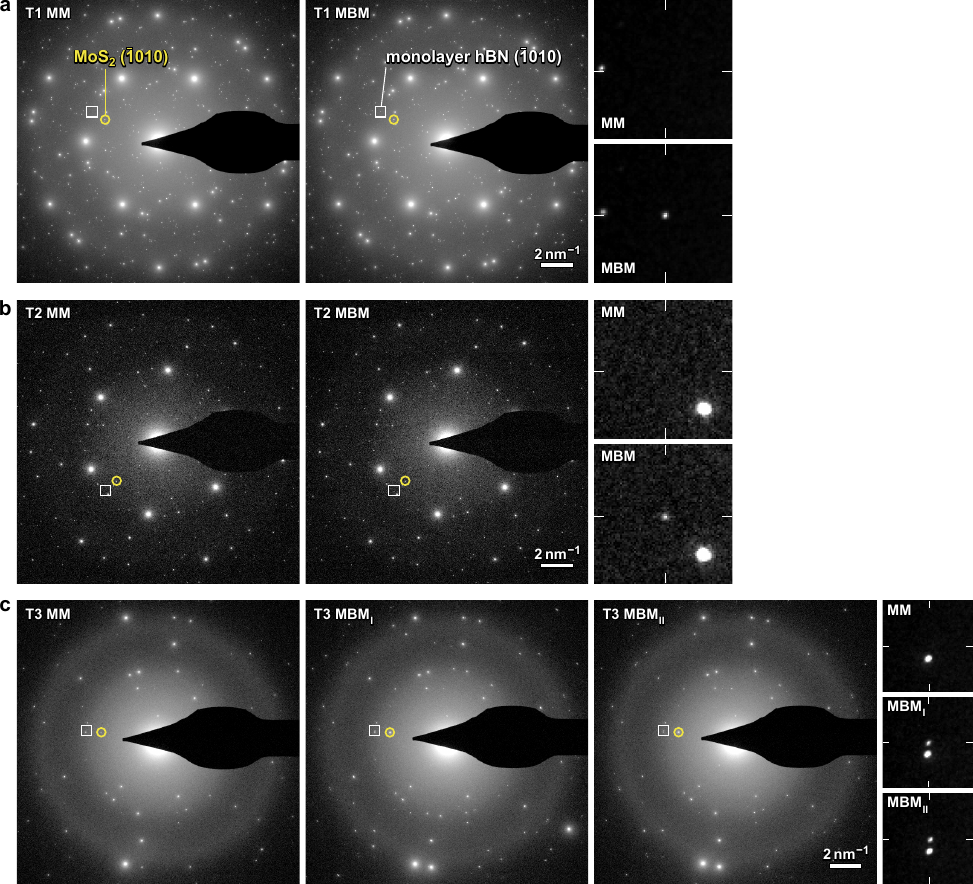}}
\caption{\textbf{Electron diffraction of the MM and MBM regions.} 
\textbf{a}--\textbf{c}, Selected-area diffraction patterns of the MM and MBM regions of devices T1 (\textbf{a}), T2 (\textbf{b}), and T3 (\textbf{c}). The circle marks the \MoS{} $(\bar{1}010)$ Bragg reflection used for the first-order dark-field images of each device. The square marks a $(\bar{1}010)$ Bragg reflection of the monolayer hBN that is present in MBM and not present in MM. Right, zoom-in views around the monolayer hBN $(\bar{1}010)$ Bragg reflection. Each image also includes another Bragg peak for reference. We can determine the relative twist angle between the monolayer hBN and \MoS{} in MBM from their diffraction spots. The hBN layer is rotated clockwise relative to \MoS{} by $+1.6$\degr{} in T1, $+0.3$\degr{} in T2, and $-0.8$\degr{} for MBM$_\mathrm{I}$ and $-0.9$\degr{} for MBM$_\mathrm{II}$ in T3, with a 60\degr{} ambiguity in each measurement. The residual twist angles arise from the limited precision of crystallographic alignment using SHG and the subsequent stacking process.}
\label{ed:electron-diffraction}
\end{figure}

\scihead{Structural and electrical characterizations}
\noindent
We first investigate the energetically stable stacking orders of the two \MoS{} layers in MBM using dark-field transmission electron microscopy (DF-TEM). As the interaction between the two \MoS{} layers is modified by the presence of the hBN spacer, it is nontrivial whether AB and BA remain the lowest-energy stacking orders in MBM. We assembled the heterostructure by cutting a monolayer \MoS{} flake into two pieces and stacking them at a target twist angle of 0$^\circ$. We used second-harmonic generation (SHG) to identify the crystallographic axes of \MoS{} and monolayer hBN and aligned these axes during stacking, as independently confirmed by electron diffraction (Extended Data Fig.~\ref{ed:electron-diffraction}). We then transferred the heterostructure onto a \SiN\ membrane for DF-TEM imaging. The heterostructure also contains a \MoS/\MoS\ (MM) region, which serves as a reference.

The first-order DF-TEM image, obtained using the first-order $(\bar{1}010)$ Bragg reflection of \MoS\ (Extended Data Fig.~\ref{ed:electron-diffraction}) under sample tilting, reveals domains with two distinct contrast levels in both MM and MBM (Fig.~\ref{fig:1}d, Supplementary Note~1) \cite{alden2013strain,yoo2019atomic,ko2023operando,van_winkle_engineering_2024}. Comparison of the observed and calculated DF-TEM contrasts for candidate stacking configurations reveals that AB and BA remain the lowest-energy stacking orders in MBM, even with the inserted hBN spacer (Supplementary Note 2). The triangular domains observed in MBM originate from the unintentional small twist angle between the top and bottom \MoS, which is often unavoidable during stacking. As in the case of a marginally twisted homobilayer  moir\'e system, the lattice reconstructs into triangular domains to expand the lowest-energy AB and BA stacking regions \cite{enaldiev2020stacking,weston2020atomic}.

\begin{figure}[htbp]
\centering
\panelabove{a}{10cm}{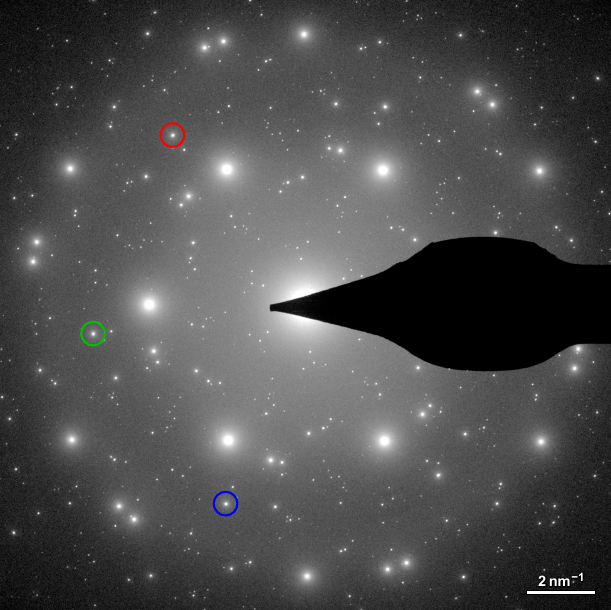}\hfill
\panelabove{b}{5.65cm}{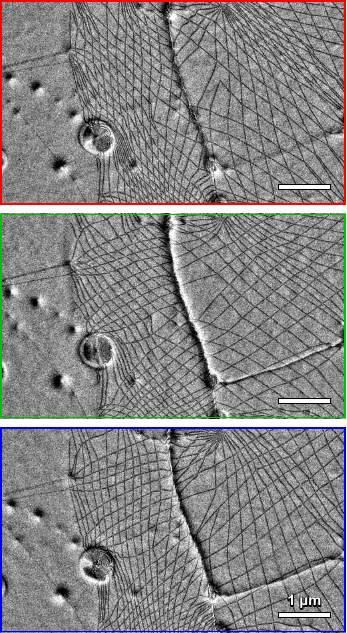}
\caption{\textbf{Second-order dark-field images for different Bragg reflections.} \textbf{a}, Electron diffraction pattern of device T1. Circles show the \MoS{} Bragg reflections used for obtaining three second-order DF-TEM images.
\textbf{b}, Second-order dark-field images obtained by using the Bragg reflections highlighted in \textbf{a}. Figure~\ref{fig:1}e is obtained by combining these three images with different colors.}
\label{ed:second-order-dark-field}
\end{figure}

We next estimate the stacking-energy barrier from the domain-wall width using second-order DF-TEM. In images obtained with a second-order $(\bar{2}110)$ Bragg reflection, AB and BA stacking exhibit equal intensity, whereas domain walls show contrast as the stacking passes through a saddle-point configuration between AB and BA \cite{alden2013strain,butz_dislocations_2014,ko2023operando}. Combining DF-TEM images obtained from three different second-order Bragg reflections  (Extended Data Fig.~\ref{ed:second-order-dark-field}) reveals the domain-wall network, as shown in Fig. \ref{fig:1}e. Each domain wall is classified by its Burgers vector, as shown by the arrows in the upper-left corner, which describes the relative displacement between the two layers across the domain wall. 
 
\begin{figure}[htbp]
\centering
\npanel{a}{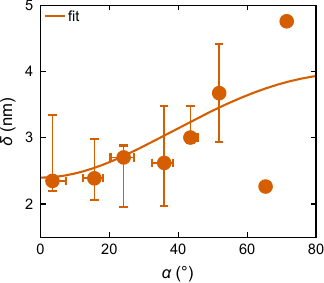}\hspace{0.5cm} \npanel{b}{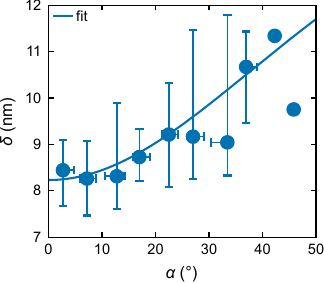}
\caption{\textbf{Orientation dependence of domain-wall width.}
\textbf{a},\textbf{b}, Domain-wall width $\delta$ versus the angle $\alpha$ between the local domain wall tangent and the Burgers vector in the MM (\textbf{a}) and MBM (\textbf{b}) regions of device T1. $\alpha = 0^\circ$ and $\alpha = 90^\circ$ correspond to shear and tensile domain walls, respectively. Circles, medians of $\delta$ and $\alpha$ of the domain-wall segments in each bin of $\alpha$; $\delta$ of each segment was obtained from line profiles averaged over about 40\,nm along the domain wall. The error bars are 16th to 84th percentiles. 
The data are fitted using $\delta=\delta_\mathrm{S}\sqrt{\cos^2{\alpha}+r^2\sin^2{\alpha}}$, where $r$ is the tensile-to-shear ratio of the width. Solid line, the fit with $r$ fixed at 1.655, the value expected for bilayer \MoS{} (Supplementary Note~4), giving $\delta_\mathrm{S}=2.40\pm0.13$\,nm in MM (\textbf{a}) and $8.23\pm0.07$\,nm in MBM (\textbf{b}); the uncertainties are the standard errors of the fit.
}
\label{ed:domain-wall-width}
\end{figure}

Fitting the intensity profiles across the domain walls (Fig.~\ref{fig:1}f, Extended Data Fig.~\ref{ed:domain-wall-width}) reveals that the domain walls in MBM are wider than those in MM by a factor of \wRatioShort. The domain-wall width $\delta$ is set by the competition between intralayer elastic energy and interlayer stacking energy \cite{alden2013strain,enaldiev2020stacking,weston2020atomic}. Because the hBN spacer is incommensurate with \MoS{}, the relative sliding of the two \MoS{} layers does not induce substantial in-plane strain in hBN. We therefore assume that the domain-wall deformation is carried out primarily by the two \MoS{} layers, giving comparable effective stiffnesses in MM and MBM. Under this assumption, the stacking-energy barrier $\Delta U_\mathrm{SP}$, defined as the energy of the saddle-point stacking relative to AB and BA, is proportional to $\delta^{-2}$ (Supplementary Note~3)\cite{alden2013strain}. Hence, we estimate that the stacking-energy barrier is approximately ten times smaller in MBM than in MM, consistent with the predictions of weaker interlayer interaction \cite{yang2025superlubric}. This reduction in barrier provides a basis for lower-energy ferroelectric switching.

The weaker interlayer interaction in MBM is further supported by the twist-angle relaxation between the two \MoS{} layers. MM contains larger domains compared to MBM in Fig.~\ref{fig:1}d; i.e., the twist angle between the two \MoS{} layers is smaller. In MM, two \MoS{} layers relax their twist angle toward alignment during stacking to lower the total energy of the system
\cite{woods_macroscopic_2016}, whereas the layers separated by an hBN spacer undergo less twist-angle relaxation due to weaker interlayer coupling \cite{figueiredo2026controlling}. 

Having established the structural properties of MBM, we next investigate its electrical properties. Figures~\ref{fig:1}g,h show Kelvin probe force microscopy (KPFM) surface-potential maps of MM and MBM, respectively. Consistent with the DF-TEM images, both maps exhibit two types of triangular domains with distinct surface potentials, corresponding to AB and BA stacking. The heterostructure is placed on a graphite flake that holds the bottom layer at a constant potential \cite{ferreira2021weak}. Thus, the surface-potential difference between adjacent domains corresponds to twice the polarization-induced interlayer potential, $2\dvp$. For MM, $2\dvp = $ 112\,mV, consistent with previous reports\cite{wang2022interfacial,weston2022interfacial,deb_cumulative_2022,liang2022optically,liang2023shear,you_sliding_2026}, whereas MBM exhibits a smaller value of 30\,mV. These results show that despite the much larger separation between the two \MoS{}, MBM retains substantial stacking-dependent polarization, with an interlayer potential approximately 27\% of that in MM.

\begin{figure}[p]
\centering
\pagefig{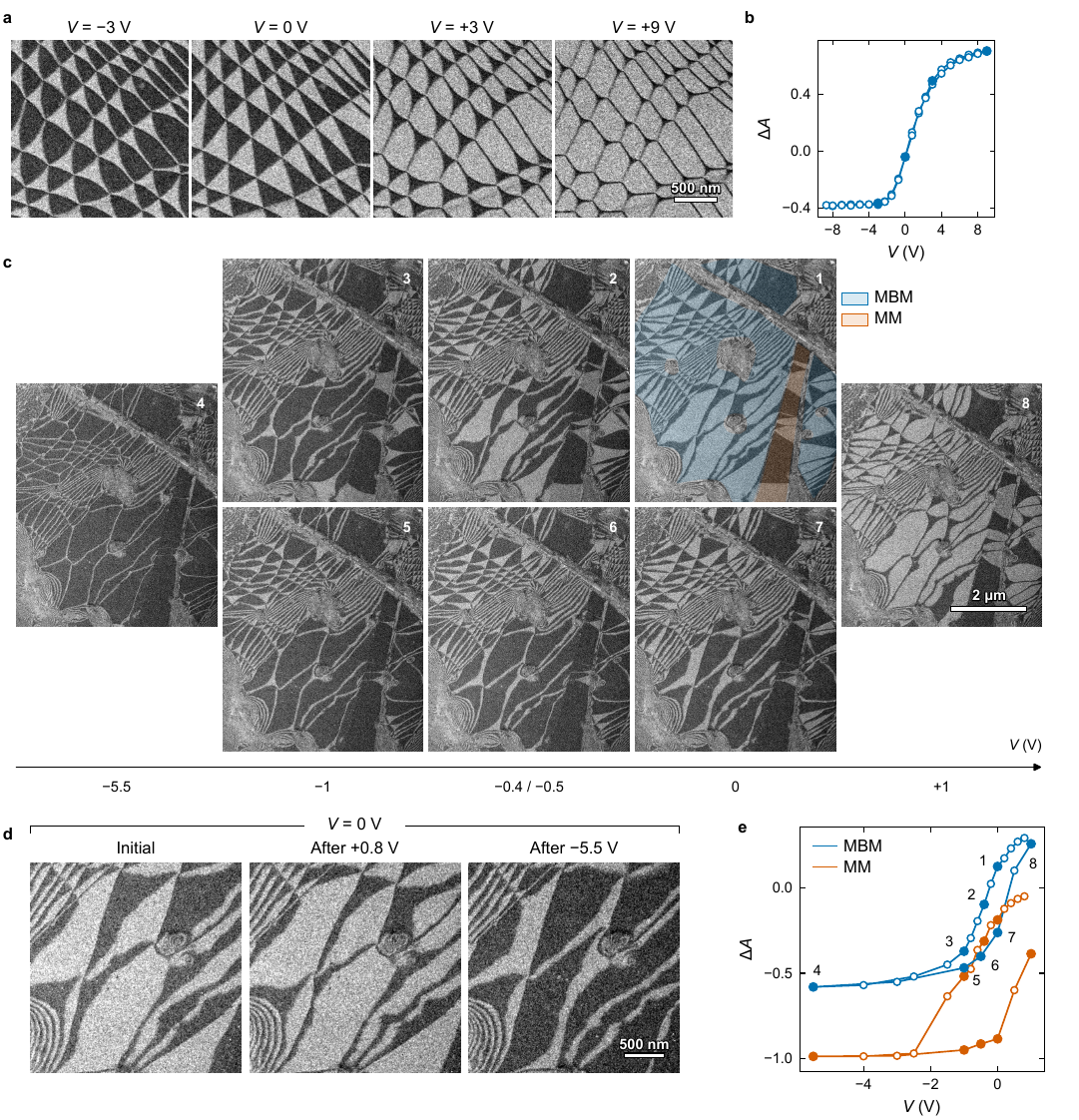}{abcde}
\caption{\textbf{Ferroelectric switching in \MoS/hBN/\MoS.}
\textbf{a}, First-order DF-TEM images of the MBM domains of device T1 as a function of voltage $V$. 
\textbf{b}, Normalized domain-area difference $\Delta A=(A_\mathrm{bright}-A_\mathrm{dark})/(A_\mathrm{bright}+A_\mathrm{dark})$ with $A$ being the area of the domains of each contrast as a function of \Vg{} for the region shown in \textbf{a}. Both forward and backward sweeps are plotted. Filled points represent the frames shown in \textbf{a}.   
\textbf{c}, First-order DF-TEM images of device T2 as a function of voltage $V$. It contains MBM regions with a small MM region as represented in the blue and orange shading in frame 1. The numbers correspond to the points in \textbf{e}. 
\textbf{d}, The MBM region at 0\,V before applying bias, after $+0.8$\,V and after $-5.5$\,V.
\textbf{e}, Normalized domain-area difference $\Delta A$ for the shaded regions in frame 1 in \textbf{c} as a function of \Vg{}. The bubbles and the large twist angle regions are excluded.  
}
\label{fig:2}
\end{figure}

\scihead{Observation of ferroelectric switching}
\noindent
To investigate whether MBM exhibits ferroelectric switching, we employed operando DF-TEM to monitor the evolution of the domain structure under an electric field. This is performed by applying a voltage between the top and bottom graphite electrodes, as shown in Fig.~\ref{fig:1}c \cite{ko2023operando,van_winkle_engineering_2024}. In the triangular domain network of MBM in device T1, bright domains expand at positive voltage, whereas dark domains expand at negative voltage (Fig.~\ref{fig:2}a). Figure~\ref{fig:2}b plots the normalized area difference $\dA$ between the bright and dark domains. In device T1, \dA{} follows $V$ with almost no hysteresis (Fig.~\ref{fig:2}b), suggesting weak pinning. The domain walls are anchored only at the screw defects (AA stacking region) created by twisting and bend freely in response to an external electric field.

Device T2, in contrast, exhibits hysteresis depending on the voltage-sweep history (Fig.~\ref{fig:2}c). Figure~\ref{fig:2}d shows the domain configurations measured in the same region at the same voltage of $V = 0$\,V, before applying voltage and after applying $+0.8$\,V and $-5.5$\,V, respectively. The domain size changes depending on the voltage history, indicating domain-wall pinning at local defects, similar to what was observed in conventional sliding ferroelectrics\cite{ko2023operando}. The hysteresis is also evident in Fig.~\ref{fig:2}e, showing the voltage dependence of \dA{} for both the MBM and MM regions. Together with the stacking-dependent polarization observed by KPFM, these results demonstrate that the \MoS/hBN/\MoS\ heterostructure is ferroelectric at room temperature, exhibiting electric-field-driven polarization switching with hysteresis.

\begin{figure}[p]
\centering
\pagefig{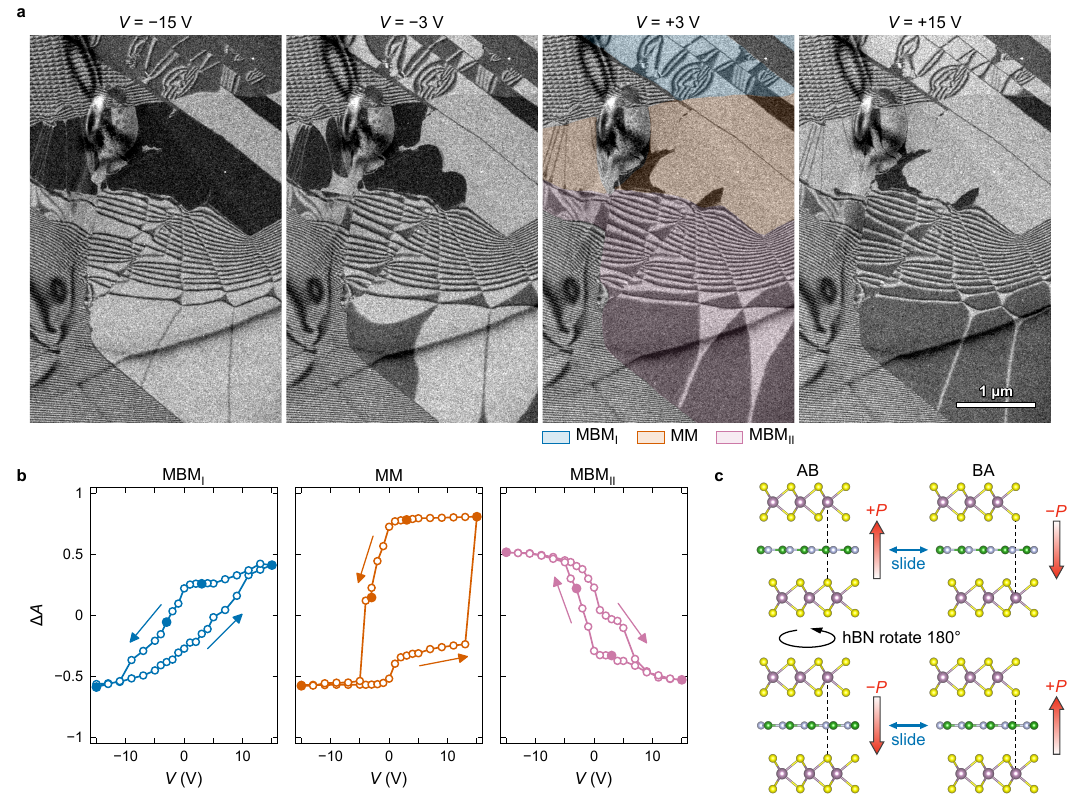}{ab}
\caption{\textbf{hBN twist angle dependence of polarization direction.}
\textbf{a}, First-order DF-TEM images of device T3 containing two types of MBM (MBM$_\mathrm{I}$, MBM$_\mathrm{II}$); the hBN spacer has a twist angle of 0$^\circ$ relative to the two \MoS{} layers in one region, whereas the twist angle is 180$^\circ$ in the other. It also contains an MM region as a reference. In the $+3$\,V image, MBM$_\mathrm{I}$, MBM$_\mathrm{II}$, and MM regions used in \textbf{b} are shaded in blue, pink, and orange, respectively. Extended Data Fig.~\ref{ed:t3-polarization-loops} presents additional data. \textbf{b}, Normalized domain-area difference \dA{} of the three regions. The bubbles and the large twist angle regions are excluded. The filled symbols correspond to the frames of \textbf{a}. The opposite responses of \dA{} to the external voltage in MBM$_\mathrm{I}$ and MBM$_\mathrm{II}$ demonstrate that the relationship between \MoS{} stacking order and polarization direction is reversed between the two regions. We can also estimate $\Delta U_\mathrm{switch}$ as 0.8, 0.09, 0.04\,fJ/\textmu m$^2$ for MM, MBM$_\mathrm{I}$, MBM$_\mathrm{II}$, respectively, showing an order-of-magnitude reduction in the ferroelectric switching energy in MBM. \textbf{c}, Our experiment shows that rotating the middle hBN while keeping the AB stacking order of \MoS\ flips the polarization direction. 
}
\label{fig:3}
\end{figure}

We further compare the switching energies of MM and MBM, the energy associated with ferroelectric polarization reversal per unit area, defined as $\Delta U_\mathrm{switch}=2P_\mathrm{2D}E_\mathrm{FE,c}$, where $P_\mathrm{2D}$ is the two-dimensional ferroelectric polarization and $E_\mathrm{FE,c}$ is the externally applied electric field across the ferroelectric layer at the coercive voltage. Note that this estimate represents the electrical work associated with ferroelectric polarization reversal, not the total device-level switching energy. Using the coercive voltages extracted from Fig.~\ref{fig:2}e and the polarization-induced interlayer potentials obtained from Fig.~\ref{fig:1}g,h, we estimate $\Delta U_\mathrm{switch} = 0.2$ and 0.02\,fJ/\textmu m$^2$ for MM and MBM, respectively (see Methods), corresponding to an order-of-magnitude reduction in switching energy for MBM. A comparable reduction is found in device T3 (Fig.~\ref{fig:3}b). Although the switching energy depends on local domain-wall pinning and can therefore vary between devices, the substantial reduction found in both devices, together with the suppressed stacking-energy barrier, demonstrates the effectiveness of structural superlubricity in reducing the energy required for ferroelectric switching.

\scihead{Twist-angle-dependent polarization direction}
\noindent
The insertion of hBN introduces an additional structural degree of freedom: its twist angle relative to the two \MoS{} layers. To investigate whether the hBN twist angle affects the ferroelectric properties, we prepared an MBM device by tearing a \MoS-aligned monolayer hBN during the first pickup and picking up the remaining half after rotating it by 180$^\circ$ relative to the first half, thereby forming two separate regions labeled MBM$_\mathrm{I}$ and MBM$_\mathrm{II}$. Although conventional SHG cannot distinguish between 0$^\circ$ and 180$^\circ$ orientations of hBN relative to \MoS, this procedure ensures that the hBN spacer in one region has a twist angle of 0$^\circ$ relative to \MoS, while the other region has 180$^\circ$. Figure~\ref{fig:3}a shows operando DF-TEM images of the two regions, with the MM region in the middle serving as a reference. Surprisingly, MBM$_\mathrm{I}$ and MBM$_\mathrm{II}$ respond oppositely to the applied voltage. In MBM$_\mathrm{I}$, bright domains expand under a positive voltage, similar to MM. In striking contrast, the same positive voltage causes dark domains to expand in MBM$_\mathrm{II}$. The normalized area difference \dA\ also highlights opposite voltage dependences between MBM$_\mathrm{I}$ and MBM$_\mathrm{II}$ (Fig.~\ref{fig:3}b). At the sample tilt angle used here, a given \MoS{} stacking order produces the same sign of DF-TEM contrast in all three regions (Supplementary Note 5). Therefore, the opposite responses to the applied electric field indicate that the relationship between \MoS{} stacking order and polarization direction is reversed between MBM$_\mathrm{I}$ and MBM$_\mathrm{II}$. In other words, rotating the hBN spacer by 180$^\circ$ while keeping the stacking order of the two \MoS\ layers reverses the polarization direction, as illustrated in Fig.~\ref{fig:3}c.

Na\"ively, one might expect that hBN acts simply as a passive spacer and that the AB/BA stacking order of the two \MoS{} layers alone determines the polarization direction. Our experiment shows that this is not the case. The polarization direction depends not only on the stacking order of the two \MoS{} layers but also on the relative twist angle between hBN and \MoS{}. This result demonstrates that hBN is not merely separating the two \MoS{} layers, but plays an active role in generating the polarization of MBM.

The substantial interlayer potential retained in MBM also points to an active role of hBN in the emergence of polarization. The separation between the two \MoS{} layers is estimated to be more than 50\% larger in MBM than in MM (MM: 6.2\,\AA; MBM: 9.5\,\AA, Supplementary Note~5). Despite this large increase, the interlayer potential of MBM remains around 27\% of that in MM. The interlayer potential of bilayer \MoS{} is theoretically predicted to decay exponentially with increasing layer separation, with a decay length of 0.45\,\AA{} \cite{ferreira2021weak}. This exponential decay would predict an interlayer potential less than 0.1\% of that in MM, much smaller than observed, if we assume that hBN simply increases the separation between the two \MoS{} layers. Taken together, the hBN-to-\MoS{} twist-angle dependence of the polarization direction and the relatively large interlayer potential retained in MBM demonstrate that both hBN and \MoS{} play a crucial role in generating the polarization. These findings establish superlubric sliding ferroelectrics as a qualitatively distinct class of ferroelectrics, differing from conventional sliding ferroelectrics not only in their reduced stacking-energy barrier but also in the physical origin of their polarization.

\begin{figure}[p]
\centering
\pagefig{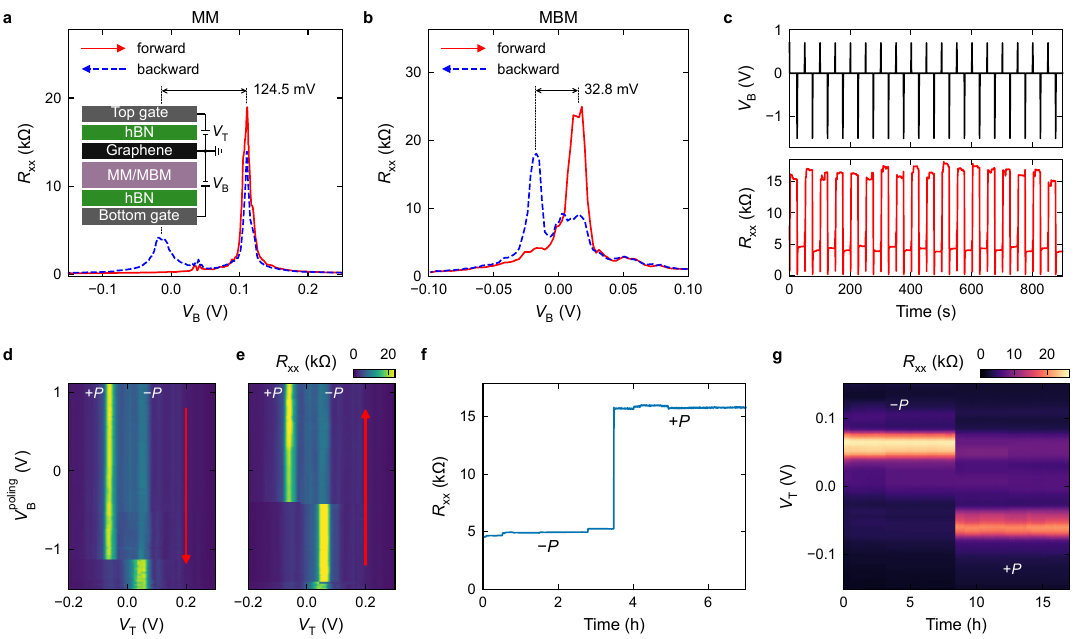}{abcdefg}
\caption{\textbf{Ferroelectric field-effect transistor based on \MoS/hBN/\MoS.}
\textbf{a}, Resistance \Rxx{} of graphene placed on MM (device P1) as a function of bottom-gate voltage \VB{} in forward and backward sweeps. Inset shows the device schematic (purple, MM or MBM). The full range scan is shown in Extended Data Fig.~\ref{ed:full-gate-sweeps}.
\textbf{b}, The corresponding sweeps for MBM (device P2).
\textbf{c}, \VB{}-pulse-induced change of resistance \Rxx{} for device P2 measured while keeping $V_\mathrm{T}=-0.068$\,V.
\textbf{d},\textbf{e}, \Rxx{} of device P2 in top-gate ($V_\mathrm{T}$) sweeps at $\VB=0$ V after applying the preceding poling voltage $V_\mathrm{B}^\mathrm{poling}$. $V_\mathrm{B}^\mathrm{poling}$ is stepped down for \textbf{d} and up for \textbf{e}, as shown by the red arrows.
\textbf{f}, Time evolution of \Rxx{} at $\VB=0$\,V and $V_\mathrm{T}=-0.06$\,V after poling at $V_\mathrm{B}^\mathrm{poling}=-1.5$\,V. 
\textbf{g}, Repeated sweep of $V_\mathrm{T}$ at $\VB=0$\,V after poling at $V_\mathrm{B}^\mathrm{poling}=-1.5$\,V.
All data were measured at $T = 1.5$\,K.}
\label{fig:4}
\end{figure}

\begin{figure}[htbp]
\centering
\widefig{\includegraphics{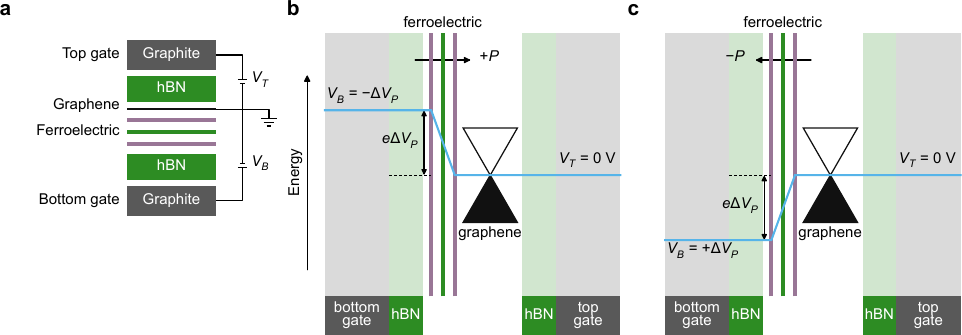}}
\caption{\textbf{Band alignment for the ferroelectric field-effect transistor measurement.} \textbf{a}, The side view of the ferroelectric field-effect transistor device, with the top-gate voltage $V_\mathrm{T}$ and the bottom-gate voltage \VB{} applied against the grounded monolayer graphene. \textbf{b},\textbf{c}, The electron potential energy across the layers at the charge-neutrality peak of the graphene, with $V_\mathrm{T}=0$ V. For the polarization up state ($+P$, \textbf{b}), the charge-neutrality peak of graphene appears at $\VB=-\dvp$.  For the polarization down state ($-P$, \textbf{c}), it appears at $\VB=+\dvp$. In the actual device, the up and down domains may coexist spatially, giving rise to two resistance peaks\cite{yasuda2021stacking,wang2022interfacial}, as shown in the backward scans of Fig.~\ref{fig:4}a,b. 
}
\label{ed:graphene-band-alignment}
\end{figure}

\scihead{Demonstration of ferroelectric field-effect transistor}
\noindent
Having established superlubric sliding ferroelectricity in MBM, we assembled it into a ferroelectric field-effect transistor to investigate its memory function. We placed monolayer graphene on MM (device P1; Fig.~\ref{fig:4}a) and MBM (device P2; Fig.~\ref{fig:4}b) to detect the charge induced by the ferroelectric polarization \cite{yasuda2021stacking,wang2022interfacial}. The ferroelectric polarization induces extra charge carriers in graphene, shifting its charge-neutrality resistance peak. The peaks on the left and right of the bottom-gate voltage $V_{\mathrm{B}}$ sweep correspond to upward and downward polarization domains, respectively (Extended Data Fig.~\ref{ed:graphene-band-alignment}). The relative heights of the two peaks reflect the relative areas of the corresponding domains, while their separation corresponds to twice the interlayer potential, $2\dvp$. We observe clear hysteresis in both the MM and MBM devices, indicating changes in the ferroelectric domain populations as $V_{\mathrm{B}}$ is swept. From the peak separations, $2\dvp$ is estimated to be 124.5\,mV for MM and 32.8\,mV for MBM, in reasonable agreement with our KPFM results in Fig.~\ref{fig:1}g,h. By applying alternating positive and negative voltage pulses to the MBM device (Fig.~\ref{fig:4}c), we repeatedly switch the polarization state, producing two distinct resistance states in graphene that can be read out at $V_{\mathrm{B}}=0$\,V, demonstrating memory operation \cite{yasuda2021stacking,yasuda2024ultrafast}.

The ferroelectric switching is more clearly observed in two-dimensional maps of graphene resistance as a function of the top-gate voltage and the bottom-gate poling voltage. We swept the bottom-gate voltage to a certain poling voltage $V_{\mathrm{B}}^{\mathrm{poling}}$, returned it to zero, and then measured the resistance as a function of the top-gate voltage $V_\mathrm{T}$. We repeated this procedure while stepping the poling voltage down (Fig.~\ref{fig:4}d) and up (Fig.~\ref{fig:4}e). Here, $V_{\mathrm{B}}^{\mathrm{poling}}$ sets the polarization state, while $V_\mathrm{T}$ tunes the carrier density of graphene to read out the polarization state. The two resistance peaks correspond to upward and downward polarization domains, as in Fig.~\ref{fig:4}b. As we step the poling voltage down in Fig.~\ref{fig:4}d, the resistance peak abruptly shifts from left to right at $-1.11$\,V, corresponding to polarization switching from up to down. When the poling voltage is stepped up, the resistance peak shifts back from right to left at $-0.41$\,V (Fig.~\ref{fig:4}e). The abrupt changes between the two resistance peaks support the ferroelectric origin of the hysteresis.

We also found that as we set the polarization down and keep measuring the resistance at $V_\mathrm{B} = 0$\,V under $T =1.5$\,K, the polarization abruptly switches to up after several hours (Fig.~\ref{fig:4}f). This abrupt switching is also evident in repeated top-gate sweeps, where the graphene charge-neutrality resistance peak suddenly shifts after a while (Fig.~\ref{fig:4}g). The preferential switching to the up state suggests that it is energetically favored in the measured region of this sample, possibly due to boundary conditions. When we prepare the polarization in the down state and wait, the domain wall eventually depins abruptly, switching the polarization to the up state (Supplementary Note 6). In contrast, conventional sliding ferroelectrics based on bilayer \MoS{} and bilayer hBN have been shown to retain their polarization for at least several hours to a month even at room temperature \cite{yasuda2021stacking,bian2024developing,yang_ferroelectric_2024}. Hence, this behavior may be facilitated by the substantially reduced stacking-energy barrier in superlubric sliding ferroelectrics.

\scihead{Discussion and conclusions}
\noindent
Our results demonstrate superlubric sliding ferroelectricity in \MoS/hBN/\MoS{}: AB and BA stacking orders of the two \MoS{} layers exhibit opposite polarization directions, which are switchable through interlayer sliding driven by an external electric field. An order-of-magnitude reduction in the stacking-energy barrier and the switching energy suggests the potential of superlubric sliding ferroelectrics for low-energy memory operation. Meanwhile, this reduced stacking-energy barrier also accompanies spontaneous polarization switching, limiting the retention time for nonvolatile memory applications in its current form. Understanding and engineering the domain-wall pinning landscape may provide a route to controlling retention times while maintaining low switching thresholds. Beyond the suppression of the static energy barrier, whether structural superlubricity at the incommensurate interfaces can also reduce dynamic friction\cite{wang_colloquium_2024} during switching remains an important open question for realizing ultrafast ferroelectric devices\cite{shi2025soliton,ke2025superlubric}.

The most striking observation in our experiment is the dependence of ferroelectric polarization on the twist angle between hBN and \MoS{}. The polarization direction reverses when hBN is rotated by 180$^\circ$, even when the top and bottom \MoS{} layers remain in the same AB stacking order. This shows that hBN is not simply a spacer but plays a central role in generating polarization. Recent theory suggests that buckling of hBN, together with hybridization between hBN and \MoS{}, leads to hybrid electronic--ionic ferroelectricity. Indeed, first-principles calculations based on this theory correctly predict the sign reversal of polarization upon rotating hBN by 180$^\circ$\cite{huang2026hybrid}. However, these calculations rely on strained commensurate supercells to approximate the incommensurate interfaces. An important next step is therefore to develop a more complete and intuitive microscopic understanding of polarization beyond the commensurate approximation.
 
Superlubric sliding ferroelectricity offers a much larger design parameter space than conventional sliding ferroelectricity. In terms of material choice, the outer layers could be formed from various 2D materials known to exhibit sliding ferroelectricity, including hBN\cite{yasuda2021stacking,viznerstern2021interfacial,woods2021charge}, various semiconducting 3R-TMDs\cite{wang2022interfacial,weston2022interfacial,ko2023operando}, and T$_\mathrm{d}$-phase TMDs\cite{fei_ferroelectric_2018,jindal_coupled_2023}. The middle layer offers additional design flexibility through its thickness and material choice, with possible candidates including few-layer hBN, graphene, and semiconducting TMDs\cite{yang2025superlubric}. Beyond material choice, the twist angle between the spacer and the outer layers need not be limited to 0$^\circ$ or 180$^\circ$, but can in principle take any angle, as the large lattice mismatch maintains interfacial incommensurability regardless of the twist angle. An important open question is how the polarization magnitude and direction, as well as the switching barrier, vary with the material choice and the angle. These investigations will help clarify the microscopic origin of superlubric sliding ferroelectricity and guide the development of higher-performance atomically thin ferroelectric memory devices. More broadly, our findings demonstrate that strong interfacial incommensurability can be harnessed not only to suppress mechanical barriers to sliding but also to engineer unconventional electronic orders, opening a new direction in materials design beyond long-wavelength moiré engineering.

\nolinenumbers
\bibliographystyle{naturemag}
\bibliography{references}

\clearpage

\clearpage

\clearpage

\clearpage

\clearpage
\smhead{Methods}

\begin{figure}[htbp]
\centering
\includegraphics{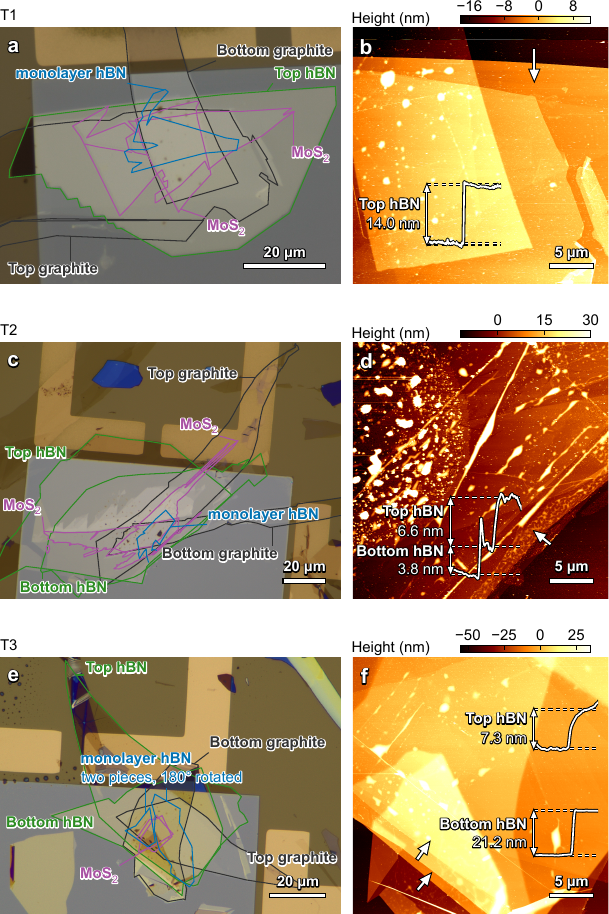}
\caption{\textbf{Optical microscope and AFM images of TEM devices.} 
\textbf{a}, Optical microscope image of device T1 with the outlines of its layers. 
\textbf{b}, AFM height map of device T1, with the height profile across the edge of the hBN along the arrow. Device T1 does not contain bottom hBN. \textbf{c},\textbf{d}, The same for device T2. \textbf{e},\textbf{f}, The same for device T3. Monolayer hBN in T3 was torn into two pieces and picked up with a 180\degr\ rotation.}
\label{ed:tem-devices}
\end{figure}

\begin{figure}[htbp]
\centering
\widefig{\includegraphics{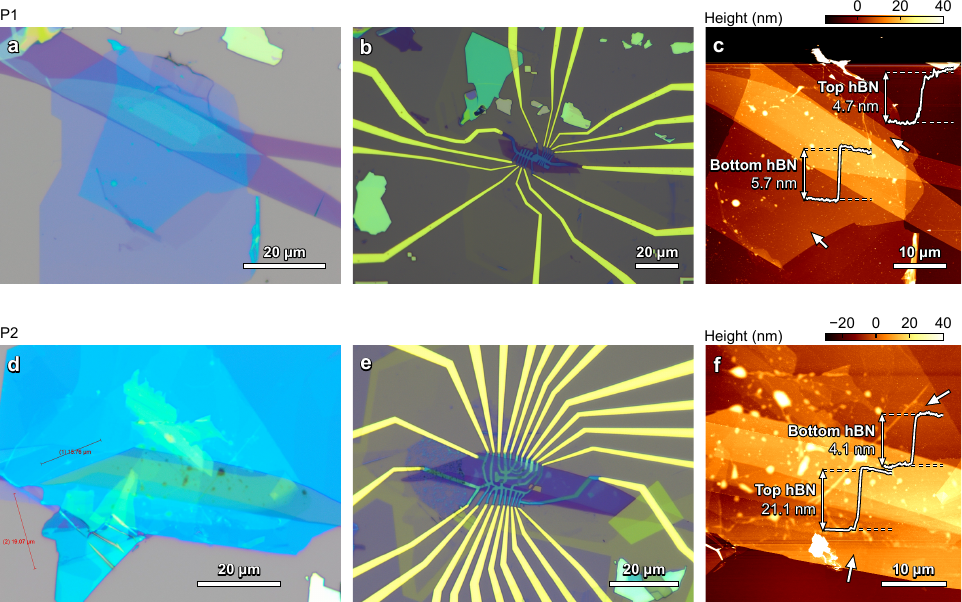}}
\caption{\textbf{Optical microscope and AFM images of transport devices.} \textbf{a},\textbf{b}, Optical microscope images of device P1, before (\textbf{a}) and after (\textbf{b}) the nanofabrication. \textbf{c}, AFM height map of device P1, with the height profile across the edge of the top or bottom hBN along the arrow. \textbf{d}--\textbf{f}, The same for device P2.}
\label{ed:transport-devices}
\end{figure}

\smsub{Device fabrication}
We fabricated three types of samples: TEM devices T1 to T3 (Extended Data Fig.~\ref{ed:tem-devices}), transport devices P1 and P2 (Extended Data Fig.~\ref{ed:transport-devices}) and the KPFM sample K1. The list of devices is summarized in Extended Data Table~1. Dielectric hBN, graphene, and \MoS\ were exfoliated onto silicon substrates with 280\,nm of SiO$_2$. Monolayer hBN was exfoliated onto 90\,nm of SiO$_2$ for better optical contrast during flake hunting. 

The stacks were assembled with a polycarbonate/polydimethylsiloxane (PC/PDMS) stamp. For TEM and transport stacks, the PC/PDMS stamp picked up, in sequence and at 100 to 120\,\degr{}C, the top graphite, the top hBN, monolayer graphene (transport devices only), the MM or MBM layers, the bottom hBN (all TEM and transport devices except T1) and the bottom graphite. For the MM and MBM layers, a monolayer \MoS{} flake was cut into two with an atomic force microscopy (AFM) tip, and the two halves were stacked at a target twist angle of 0\degr, which sets their parallel orientation. The hBN monolayers were identified by their optical contrast \cite{gorbachev2011hunting} and their crystallographic axes aligned with the \MoS{} by second-harmonic generation (SHG). In device T3, a monolayer hBN was torn into two during pickup, and its second half was picked up after a rotation of 180\degr{} relative to the first. Although conventional SHG cannot distinguish between the 0$^\circ$ and 180$^\circ$ orientations of hBN relative to \MoS{}, this procedure ensures that the hBN spacer in one region has a twist angle of 0$^\circ$ relative to \MoS{}, whereas that in the other region has a twist angle of 180$^\circ$.

The TEM stacks were first released onto SiO$_2$ and tip-cleaned to push out bubbles, then picked up again with PC/PDMS and released at 200\,\degr{}C onto a \SiN{} membrane. The PC was removed by rinsing in chloroform and isopropanol. The membrane substrates were made from 400-\um-thick intrinsic $\{100\}$ silicon coated on both sides with 50\,nm of stoichiometric \SiN{} by low-pressure chemical vapor deposition: a window was etched into the \SiN{} on the back side in a reactive ion etcher with CHF$_3$/O$_2$, and the silicon was then etched in 30\% KOH at 80\,\degr{}C until only the \SiN{} film on the front side was left. Electrodes were then patterned on the substrate by photolithography and electron-beam evaporation. 

The stacks of the transport devices were released at 180\,\degr{}C onto prepatterned electrodes. The devices were then patterned by electron-beam lithography, etched in a reactive ion etcher with O$_2$ (graphite) and CHF$_3$/O$_2$ (hBN and the other layers) and contacted with evaporated one-dimensional contacts with Cr/Au.

The KPFM sample was also assembled using the PC/PDMS stamp. The stamp picked up the top hBN, the MM or MBM layers, and the bottom graphite. The stack was released at 180\,\degr{}C onto a silicon substrate covered with evaporated gold. The top hBN was then dragged off with a dome-shaped PVC/PDMS stamp to expose a clean, residue-free surface for the surface-potential measurement \cite{pack_sliding_2026}.

\smsub{Transmission electron microscopy}
All TEM data were taken at room temperature on a Cs-corrected Thermo Fisher Scientific Spectra 300 X-CFEG microscope operated at 120\,kV. DF-TEM images were recorded with an objective aperture selecting a first-order $(\bar{1}010)$ or a second-order $(\bar{2}110)$ Bragg reflection of \MoS{}, so that the image is formed only by the interfering electron beams diffracted by the two \MoS{} layers, without being affected by the Bragg reflections of hBN and graphite. First-order images were recorded with the sample tilted by about 5\degr{} and second-order images without tilt; domains of the two stacking orders differ in contrast in the former, and domain walls appear in the latter.

For operando DF-TEM imaging, the voltage between the top and bottom graphite electrodes was applied using a sourcemeter (Keithley, 2450) connected to  a commercially available double-tilt heating/biasing holder (DENSsolutions Wildfire system with lightning upgrade). Although tilted DF-TEM distinguishes the two stacking domains \cite{brown_twinning_2012}, we cannot correlate the dark/bright domains with AB/BA in our experiment. This is because the contrast depends on which  \((\bar1010)\) Bragg reflection we choose, which we cannot know unless we identify the crystal orientation of \MoS\ with atomic-resolution TEM, which is outside the scope of our current work. We redefined the sign of \Vg{} in each device by the response of MM: \Vg{} is positive when the bright MM domains grow. 

In device T1, the bottom graphite electrode is in direct contact with \MoS{}, allowing charge transfer between them. At large negative voltages, the Fermi level of graphite approaches the conduction band edge of \MoS{} and becomes approximately pinned there \cite{li_asymmetric_2018}. Consequently, a further increase in the applied voltage mainly adds carriers in \MoS{} rather than increasing the electric field across the MBM. This explains why \dA{} changes much less between $-3$\,V and $-9$\,V as compared to the change under positive bias (Fig.~\ref{fig:2}b).

\smsub{Kelvin probe force microscopy}
The surface potential was mapped by frequency-modulation Kelvin probe force microscopy (FM-KPFM) in single-pass tapping mode on a Bruker Dimension Icon microscope at room temperature, with Pt--Ir-coated FMV-PT tips at a scan rate of 0.5\,Hz. The ferroelectric is placed on bottom graphite, which directly touches the substrate covered with gold and provides an even surface potential for the ferroelectric layer to sit on. The gold is connected to the AFM stage using carbon tape. The bias, an a.c. component of 6\,V at 2\,kHz and the d.c. feedback voltage, was applied to the AFM stage and the tip was grounded. Figures~\ref{fig:1}g,h are scans of the MM and the MBM regions of sample K1.

\smsub{Estimation of the switching energy}
We estimate the energy associated with ferroelectric polarization reversal per unit area as $\Delta U_\mathrm{switch}=2P_\mathrm{2D}E_\mathrm{FE,c}$, where $P_\mathrm{2D}$ is the two-dimensional ferroelectric polarization (dipole moment per unit area) and $E_\mathrm{FE,c}$ is the externally applied electric field across the ferroelectric layer at the coercive voltage. The coercive voltage $V_\mathrm{c}$ of each region is determined as the half-width of its \dA{} loop in Fig.~\ref{fig:2}e, measured at the midpoint between the maximum and minimum \dA{} values. Treating the ferroelectric layer and surrounding hBN dielectrics as capacitors in series, the coercive field is given by $E_\mathrm{FE,c}=V_\mathrm{c}/(d_\mathrm{FE}+d_\mathrm{hBN}\varepsilon_\mathrm{FE}/\varepsilon_\mathrm{hBN})$, where $d_\mathrm{FE}$ is the thickness of the ferroelectric layer (MM or MBM), $d_\mathrm{hBN}$ is the total thickness of the top and bottom hBN dielectrics, and $\varepsilon_\mathrm{FE}$ and $\varepsilon_\mathrm{hBN}$ are their respective relative dielectric constants. We use $\varepsilon_\mathrm{hBN}=2.5$, estimated from the gate capacitance of the hBN dielectrics in ref.~\citen{min2026anomalous}, and $\varepsilon_\mathrm{FE}=6.4$ for MM\cite{laturia2018dielectric} and $\varepsilon_\mathrm{FE}=4.8$ for MBM.

The two-dimensional polarization is related to the polarization-induced interlayer potential \dvp{} by $P_\mathrm{2D}=\varepsilon_0\varepsilon_\mathrm{FE}\Delta V_\mathrm{P}$, where $\varepsilon_0$ is the vacuum permittivity. The potential difference \dvp{} can be estimated from KPFM measurements. Combining these expressions, the switching energy per unit area is estimated as $\Delta U_\mathrm{switch}=2P_\mathrm{2D}E_\mathrm{FE,c}=2\varepsilon_0V_\mathrm{c}\Delta V_\mathrm{P}/(d_\mathrm{FE}/\varepsilon_\mathrm{FE}+d_\mathrm{hBN}/\varepsilon_\mathrm{hBN})$. Note that this estimate represents the electrical work associated with ferroelectric polarization reversal, and does not include contributions from capacitive charging, leakage currents, and dissipation in the external circuit. It therefore characterizes the polarization-switching contribution to the energy consumption instead of the total device-level switching energy. 

From the Kelvin probe maps in Fig.~\ref{fig:1}g,h, \dvp{} is estimated to be 56\,mV for MM and 15\,mV for MBM. Using the coercive voltages of $V_\mathrm{c}=0.85$\,V (MM) and 0.33\,V (MBM) from Fig.~\ref{fig:2}e, we estimate $\Delta U_\mathrm{switch}$ to be approximately 0.2\,fJ/\textmu m$^2$ for MM and 0.02\,fJ/\textmu m$^2$ for MBM in device T2. For device T3, the switching energy is calculated assuming the same \dvp{} magnitude in MBM$_\mathrm{I}$ and MBM$_\mathrm{II}$.

\smsub{Transport measurements}
Both devices P1 and P2 were measured in a TeslatronPT cryostat (Oxford Instruments). Although the ferroelectricity is demonstrated at room temperature with KPFM and DF-TEM, we performed all the transport measurements at a low temperature of 1.5\,K to distinguish the two peaks originating from different polarization states. The four-probe resistance was measured with lock-in amplifiers (SRS, SR860) at 17.777\,Hz and voltage preamplifiers (Basel Precision Instruments, SP1004), with a time constant of 300\,ms, using an a.c. current of 1\,nA (P1) or 10\,nA (P2) measured with a current preamplifier (Basel Precision Instruments, SP983c-IF), while the bottom-gate voltage \VB{} or the top-gate voltage $V_\mathrm{T}$ was swept with sourcemeters (Keithley, 2450). 
For the pulse-switching measurement in Fig.~\ref{fig:4}c, \VB{} was set alternately to $+0.7$\,V and $-1.5$\,V to switch between the two polarization states, and returned to 0\,V after each pulse. Between consecutive pulses, the device was held for about 24\,s at $\VB=0$ V and $V_\mathrm{T}=-0.068$\,V, where the resistance was read.
For the two-dimensional maps in Fig.~\ref{fig:4}d,e, \VB{} was ramped to a given poling voltage $V_{\mathrm{B}}^{\mathrm{poling}}$ and back to 0\,V, and $V_\mathrm{T}$ was then swept from $-0.2$ to $+0.3$\,V at $\VB=0$ V to read out the polarization state of the ferroelectric layer. This sequence was repeated as the poling voltage was stepped down from $+1.1$ to $-1.5$\,V (Fig.~\ref{fig:4}d) and then back up (Fig.~\ref{fig:4}e).

\nend{Use of language models}
Large language models (Claude, Anthropic; ChatGPT and Codex, OpenAI) were used to assist with data analysis, to write the code that plots the figures, and to check and proofread the manuscript. The authors verified all analyses and code produced with these tools and take full responsibility for the content of the paper.

\nend{Acknowledgements} We thank Young-Woo Son and Yuan Cao for fruitful discussions.

\nend{Funding} This work was supported by the Office of Naval Research (ONR) under Award No. N00014-26-1-2259. Transmission electron microscopy imaging was partially supported by a SPROUT award from Cornell Duffield  Engineering. This work made use of the Cornell Center for Materials Research shared instrumentation facility. The Thermo Fisher Scientific Spectra 300 X-CFEG was acquired with support from PARADIM, NSF Materials Innovation Platforms (MIP; DMR-2039380) and Cornell University. This work was performed in part at the Cornell NanoScale Facility, a member of the National Nanotechnology Coordinated Infrastructure (NNCI), which is supported by the National Science Foundation (Grant NNCI-2025233). L.B. and D.A.M. acknowledge support by the National Science Foundation (NSF) Platform for the Accelerated Realization, Analysis, and Discovery of Interface Materials (PARADIM) under cooperative agreement no. DMR-2039380. J.H. and D.B. acknowledge support from the NTU Startup Grant (Award Number 025661-00003). K.W. and T.T. acknowledge support from the CREST (JPMJCR24A5), JST and World Premier International Research Center Initiative (WPI), MEXT, Japan.

\nend{Author contributions} K.Y. conceived the project. Z.Y. and L.H. fabricated the samples. Z.Y. and L.H. performed SHG measurements with support from K.L., K.F.M., and J.S. L.B. and Z.Y. performed DF-TEM imaging with support from D.A.M. L.H. and Z.Y. performed KPFM measurements. Z.Y. performed transport measurements. K.W. and T.T. synthesized hBN. Z.Y., L.B., L.H., and K.Y. analyzed and interpreted the results with input from J.H. and D.B. Z.Y. and K.Y. wrote the manuscript with input from all authors.

\nend{Competing interests} The authors declare no competing interests.

\nend{Additional information} Supplementary Information is available for this paper. Correspondence and requests for materials should be addressed to Kenji Yasuda.

\clearpage
\nolinenumbers
\nedstart
\begin{pdfwidepage}

\begin{table}[p]
\centering
\small
\caption{\textbf{List of devices.} The thicknesses of the hBN layers were measured by AFM.} 

\begin{tabularx}{\linewidth}{
@{}
l
l
>{\raggedright\arraybackslash}p{\devicehbnwidth}
>{\raggedright\arraybackslash}p{\deviceferrowidth}
>{\raggedright\arraybackslash}X
>{\raggedright\arraybackslash}X
@{}
}
\hline
Sample & Purpose & Top/Bottom hBN thickness (nm) & Ferroelectric layers & Figures & Other information\\
\hline
T1 & DF-TEM & 14.0 / none & MBM, MM & Fig.~\ref{fig:1}d--f; \ref{fig:2}a,b; Extended Data Fig.~\ref{ed:tem-devices}, \ref{ed:electron-diffraction}, \ref{ed:second-order-dark-field}, \ref{ed:domain-wall-width} & \MoS\ in contact with bottom graphite \\
T2 & DF-TEM & 6.6 / 3.8 & MBM, MM & Fig.~\ref{fig:2}c--e; Extended Data Fig.~\ref{ed:tem-devices}, \ref{ed:electron-diffraction} &\\
T3 & DF-TEM & 7.3 / 21.2 & MBM$_\mathrm{I}$, MBM$_\mathrm{II}$, MM & Fig.~\ref{fig:3}a,b; Extended Data Fig. \ref{ed:tem-devices},  \ref{ed:electron-diffraction}, \ref{ed:t3-polarization-loops}; Supplementary Fig. \ref{supp:tilt-contrast} & hBN spacer in two pieces, the second one rotated by 180\degr\\
P1 & Transport & 4.7 / 5.7 & MM & Fig.~\ref{fig:4}a; Extended Data Fig.~\ref{ed:transport-devices}, \ref{ed:full-gate-sweeps} & Graphene is placed on the ferroelectric\\
P2 & Transport & 21.1 / 4.1 & MBM & Fig.~\ref{fig:4}b--g; Extended Data Fig.~\ref{ed:transport-devices}, \ref{ed:full-gate-sweeps} & Graphene is placed on the ferroelectric\\
K1 & KPFM & none & MBM, MM & Fig.~\ref{fig:1}g,h & Ferroelectric is placed on bottom graphite\\
\hline
\end{tabularx}

\end{table}

\end{pdfwidepage}

\clearpage

\clearpage
\clearpage

\clearpage
\clearpage
\begin{figure}[htbp]
\centering
\widefig{\includegraphics{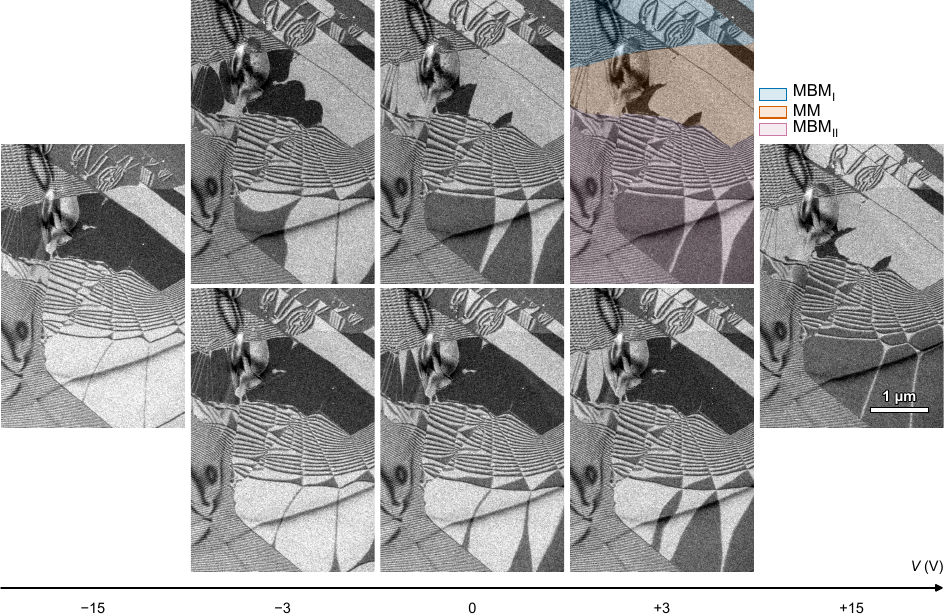}}
\caption{\textbf{Detailed first-order DF-TEM images of device T3.} First-order DF-TEM frames of device T3 as a function of voltage $V$ showing hysteresis. }
\label{ed:t3-polarization-loops}
\end{figure}

\clearpage

\clearpage
\clearpage
\begin{figure}[htbp]
\centering
\widefig{\includegraphics{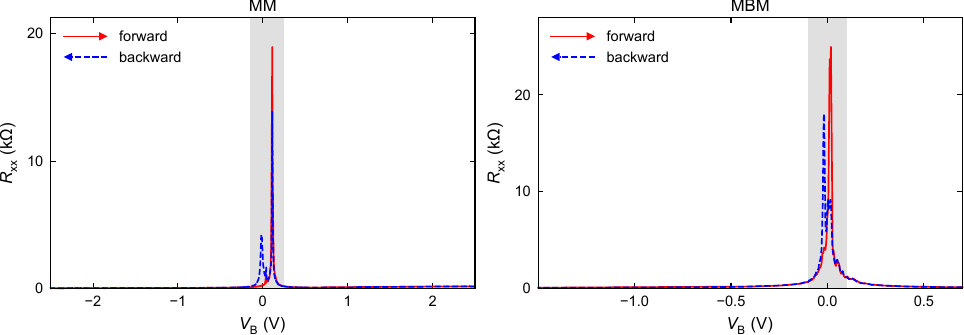}}
\caption{\textbf{Full range bottom-gate sweeps.} Resistance \Rxx{} against the bottom-gate voltage \VB{}, forward (solid lines) and backward (dashed lines), over the full sweep range for device P1 (MM, left) and device P2 (MBM, right). Gray bands represent the ranges of \VB{} shown in Fig.~\ref{fig:4}a,b.}
\label{ed:full-gate-sweeps}
\end{figure}

\ifwithsm
\nsistart

\smhead{Supplementary Notes}
\setcounter{equation}{0}\renewcommand{\theequation}{S\arabic{equation}}\renewcommand{\theHequation}{si.\arabic{equation}}

\smsub{Supplementary Note 1. DF-TEM intensity and contrast in first-order diffraction}
In both MM and MBM, the electron beam is diffracted by the top and the bottom \MoS{} layers, and the two diffracted beams interfere. This interference depends on the stacking order, and it gives rise to the contrast between AB and BA domains in first-order DF-TEM images when the sample is tilted \cite{brown_twinning_2012}.

Let $\mathbf{u}$ be the in-plane displacement of the top \MoS{} layer relative to the bottom one, with $\mathbf{u}=0$ being AA stacking. AB and BA stacking are then $\mathbf{u}_\mathrm{AB}=\tfrac{1}{3}[\bar{1}010]$ and $\mathbf{u}_\mathrm{BA}=-\mathbf{u}_\mathrm{AB}=\tfrac{1}{3}[10\bar{1}0]$, up to a lattice vector. Following the kinematic description of a bilayer in ref.~\citen{sung_stacking_2019}, the intensity of a single Bragg reflection $\mathbf{g}$ in a tilted DF-TEM image can be written as
\begin{equation}
I=4\lvert F_0\rvert^2\cos^2\!\left[\tfrac{1}{2}\left(\mathbf{g}\cdot\mathbf{u}+k_zd\right)\right],
\label{eqS1}
\end{equation}
where $F_0$ is the structure factor of one \MoS{} layer, \(\mathbf g\) is the reciprocal lattice vector of the Bragg reflection (including the factor of \(2\pi\)), $k_z$ is the out-of-plane component of the momentum transfer of the diffracted electrons (Supplementary Fig.~\ref{supp:ewald}), and $d$ is the separation between the two \MoS{} layers. For the first-order \((\bar1010)\) Bragg reflection, $\mathbf{g}\cdot\mathbf{u}=\mp2\pi/3$ (modulo $2\pi$) for AB and BA stacking, respectively. From equation~(\ref{eqS1}), the contrast between them is
\begin{equation}
C=\frac{I_\mathrm{AB}-I_\mathrm{BA}}{I_\mathrm{AB}+I_\mathrm{BA}}=\frac{\sqrt{3}\sin\varphi}{2-\cos\varphi+I_\mathrm{b}},\qquad \varphi=k_zd,
\label{eqS3}
\end{equation}
where $I_\mathrm{b}\ge0$ is a background signal. The contrast vanishes at $\varphi=0$, appears as the sample is tilted, and changes sign when $|\varphi|$ passes $\pi$ (Supplementary Note~5).

\smsub{Supplementary Note 2. Identifying the stacking order for MBM domains}
In MM, AB and BA are known to be the two lowest-energy stacking orders, as identified by atomic-resolution imaging \cite{weston2020atomic}. In MBM, the hBN spacer modifies the interaction between the two \MoS{} layers, so it is not known a priori whether AB and BA remain the lowest-energy stacking orders. Here, we identify the stacking order of the MBM domains without atomic-resolution imaging, from the symmetry of the candidate stacking orders and the number of intensity levels in first- and second-order DF-TEM images (Supplementary Fig.~\ref{supp:stacking-order}).

The monolayer hBN spacer and \MoS{} have a large lattice mismatch, leading to substantial variations in local atomic registry between neighboring unit cells. Consequently, the dependence of the stacking energy on the in-plane position of hBN relative to the \MoS{} layers is expected to be strongly suppressed, allowing us to describe the stacking energy primarily as a function of the relative displacement $\mathbf{u}$ between the two \MoS{} layers. Symmetry operations that transform $\mathbf{u}$ while preserving the crystallographic orientations of the constituent layers leave the stacking energy unchanged. Since both \MoS{} and hBN possess threefold rotational symmetry, the stacking energy is invariant under a 120$^\circ$ rotation of $\mathbf{u}$. Reflection across the hBN plane exchanges the two \MoS{} layers, transforming $\mathbf{u}$ into $-\mathbf{u}$ without changing the stacking energy. Together, these two operations give rise to an effective sixfold rotational symmetry of the stacking-energy landscape. When hBN is crystallographically aligned with \MoS{}, reflection across their common vertical mirror planes also preserves the stacking energy. The stacking-energy landscape therefore exhibits an effective $D_6$ symmetry in displacement space. Based on these symmetries, we can classify the possible locations of energy minima according to their degeneracy $N$ (the number of symmetry-equivalent stacking orders): $N=1$ for AA stacking, $2$ for AB/BA stacking, $3$ for saddle-point (SP) stacking midway between AB and BA, $6$ for other points on mirror-symmetry lines, and $12$ for generic positions.

The hBN spacer does not contribute to the DF-TEM intensity when the objective aperture selects only a Bragg reflection of \MoS{}. Hence, equation~(\ref{eqS1}) applies to MBM as in MM, with a larger interlayer spacing $d$. Using this equation, we calculate the expected intensity for all in-plane displacements $\mathbf{u}$ (Supplementary Fig.~\ref{supp:stacking-order}a,b) and count the number of distinct intensity levels in the first- and second-order images (Supplementary Fig.~\ref{supp:stacking-order}c).

In a tilted first-order image with $\mathbf{g}_1\parallel(\bar{1}010)$, AB and BA stackings provide two intensity levels. SP stackings also give two. AA gives one intensity level, and all other candidates give three or more (Supplementary Fig.~\ref{supp:stacking-order}a,c). 
Since we observe two intensity levels among the domains of the MBM region (Fig.~\ref{fig:1}d), the candidates for the lowest stacking energy are AB/BA and SP.

A zero-tilt second-order image with $\mathbf{g}_2\parallel(\bar{2}110)$ can distinguish between AB/BA and SP. SP stackings give two intensity levels (Supplementary Fig.~\ref{supp:stacking-order}b,c), whereas AB and BA both give the same intensity. In the second-order images, all domains of MBM have the same intensity and only the domain walls appear as dark lines (Fig.~\ref{fig:1}e and Extended Data Fig.~\ref{ed:second-order-dark-field}b), as expected for AB and BA. Hence, we can conclude that AB and BA are the lowest-energy stacking orders in MBM domains.

\smsub{Supplementary Note 3. Width of the domain walls and the stacking-energy barrier}
Across a domain wall between the AB and BA domains, $\mathbf{u}$ changes by the Burgers vector $\mathbf{b}=\tfrac{1}{3}\langle\bar1010\rangle$, of length $b=1.82$\,\AA{} for \MoS{}. Namely, $\mathbf{u}=\mathbf{u}_\mathrm{AB}+u\mathbf{b}/b$, where $u$ changes from $0$ to $b$ as it goes through AB to BA. Here, the energy of the domain wall per unit length is \cite{shi2025soliton}
\begin{equation}
E_l=\int\left[\frac{K}{2}\left(\frac{\mathrm{d}u}{\mathrm{d}x}\right)^2+\frac{\Delta U_\mathrm{SP}}{2}\left(1-\cos\frac{2\pi u}{b}\right)\right]\mathrm{d}x ,
\end{equation}
where $x$ is the distance perpendicular to the domain wall. The first term is the elastic energy and the second term is the stacking energy. $K$ is the effective stiffness for the relative displacement and $\Delta U_\mathrm{SP}$ is the energy of SP stacking relative to AB and BA. Using the variational principle, the energy-minimizing profile takes the sine-Gordon form, $u_{\mathrm{SG}}(x)=(2b/\pi)\arctan[\exp(x/\delta)]$, with
\begin{equation}
\delta=\frac{b}{2\pi}\sqrt{\frac{2K}{\Delta U_\mathrm{SP}}}.
\label{domain_wall_width}
\end{equation}

Among the three possible Burgers vectors, a domain wall is visible for two vectors that give  $\mathbf{g}\cdot\mathbf{b}=\pm2\pi$ \cite{alden2013strain}. In a second-order image recorded without tilting the sample ($k_z\simeq0$), equation~(\ref{eqS1}) gives $I\propto\cos^2(\mathbf{g}\cdot\mathbf{u}/2)$. Plugging in $u_\mathrm{SG}(x)$ gives us $\tanh^2(x/\delta)$. We therefore can obtain $\delta$ by fitting the intensity profiles across the domain walls with $I(x)=c_0+c_1\tanh^2(x/\delta)$, where $c_0$ is the background (Fig.~\ref{fig:1}f).

To compare MBM with MM, we need the stiffness of MBM. Because the monolayer hBN has incommensurate interfaces with \MoS, a slide of one \MoS{} layer over the other almost does not strain the spacer. We therefore assume that the domain-wall deformation is primarily accommodated by the two \MoS{} layers, with negligible contribution from the hBN spacer, so that MBM has approximately the same effective elastic stiffness as MM. Therefore, based on equation (\ref{domain_wall_width}), we can show $\Delta U_\mathrm{SP}\propto\delta^{-2}$, from which we can estimate the relative stacking-energy barrier of MBM with respect to MM. 

\smsub{Supplementary Note 4. Orientation dependence of the domain-wall width}
The domain-wall width increases with the effective stiffness $K$ in equation~(\ref{domain_wall_width}), which depends on the angle $\alpha$ between the local tangent of the domain wall and its Burgers vector $\mathbf{b}$. A domain wall parallel to $\mathbf{b}$ ($\alpha=0\degr$) shears the two \MoS{} layers, whereas a domain wall perpendicular to it ($\alpha=90\degr$) stretches one layer and compresses the other. Because a layer is stiffer under tension than under shear, tensile domain walls are wider than shear domain walls. The direction of $\mathbf{b}$ for each domain wall is identified from the three second-order DF-TEM images (Extended Data Fig.~\ref{ed:second-order-dark-field}): the domain wall is invisible in the image whose Bragg reflection $\mathbf{g}$ is perpendicular to $\mathbf{b}$ ($\mathbf{g}\cdot\mathbf{b}=0$) and visible in the other two. 

The effective stiffness $K$ varies as $K(\alpha)\propto G\cos^2\alpha+[E/(1-\nu^2)]\sin^2\alpha$ (ref.~\citen{alden2013strain}), where $E$, $G=E/[2(1+\nu)]$ and $\nu$ are the Young's modulus, the shear modulus and the Poisson ratio of \MoS{}, respectively. The first term of $K(\alpha)$ is the shear contribution and the second is the tensile contribution. Because equation~(\ref{domain_wall_width}) gives $\delta\propto K^{1/2}$ at a fixed $\Delta U_\mathrm{SP}$, the width follows 
\[ \delta(\alpha)=\delta_\mathrm{S}\sqrt{\cos^2\alpha+r^2\sin^2\alpha}, \qquad r=\sqrt{\frac{K(90\degr)}{K(0\degr)}}=\sqrt{\frac{2}{1-\nu}}, \]
where $\delta_\mathrm{S}$ is the width of shear ($\alpha=0\degr$) domain walls. Using $\nu=0.27$ for \MoS{} (ref.~\citen{enaldiev2020stacking}), the tensile-to-shear width ratio is $r=1.655$. We fixed $r$ at this value for both MM and MBM, assuming that the hBN spacer remains unstrained at the domain wall (Supplementary Note~3). We estimated the values of $\delta_\mathrm{S}$ of MM and MBM from the fitting in Extended Data Fig.~\ref{ed:domain-wall-width}.

\smsub{Supplementary Note 5. Distance between the two \MoS{} layers in MBM} 
The simple addition of the hBN thickness (3.3 \AA) to the \MoS{} thickness (6.2 \AA) provides the interlayer distance between the \MoS{} in MBM as 9.5 \AA. We can confirm that this estimation is correct by looking at the change of the contrast as a function of tilting angle in first-order DF-TEM.

Supplementary Fig.~\ref{supp:tilt-contrast}a shows the first-order DF-TEM images of device T3 with different sample tilt angles $\beta$, which contain two MBM regions, MBM$_\mathrm{I}$ and MBM$_\mathrm{II}$, and an MM region between them. In each of the three regions, we measured the median count $I$ of two domains, marked in Supplementary Fig.~\ref{supp:tilt-contrast}b, and plotted their contrast $C$ in Supplementary Fig.~\ref{supp:tilt-contrast}c. The contrast changes as a function of tilt angle, and importantly, the sign of the contrast for a given domain reverses between $\beta = 7.0^\circ$ and $11.0^\circ$ for MBM$_\mathrm{I}$ and MBM$_\mathrm{II}$. 

The tilt-angle dependence of the contrast can be understood from equation (\ref{eqS3}). Based on the equation, the sign of the contrast reverses when $|\varphi|=|k_zd|$ crosses $\pi$. The elastic scattering at large $k_0$ limit gives (Supplementary Fig.~\ref{supp:ewald})
\begin{equation}
k_z=\sqrt{k_0^2\cos^2\beta-g^2-2k_0g\sin\beta}-k_0\cos\beta\approx-\left(g\tan\beta+\frac{g^2}{2k_0\cos^3\beta}\right),
\end{equation}
with $g=|\mathbf{g}|=22.96$\,nm$^{-1}$ for \((\bar1010)\) Bragg reflection and $k_0=2\pi/\lambda=1876$\,nm$^{-1}$ the wave number of the electrons at 120\,kV. The second term comes from the curvature of the Ewald sphere; neglecting it gives $|k_z|=g\tan\beta$, as used in Supplementary Fig.~\ref{supp:stacking-order}, and $k_z=0$ without tilt. Using the interlayer distances of 6.2 \AA\ and 9.5 \AA\ for MM and MBM, respectively, the contrast reversal should happen at $\beta=12.1\degr$ in MM and at $7.8\degr$ in MBM. This explains the sign reversal of the contrast of MBM. The calculated contrast matches the experimentally observed contrast well (Supplementary Fig.~\ref{supp:tilt-contrast}c), confirming the validity of the estimation of the distance between the \MoS{} layers for MBM.

This further provides important information on the correlation between the stacking order and the polarization direction. At the tilt angle of $\beta=5.0\degr$ used for the DF-TEM images in Fig.~\ref{fig:3}a, each stacking order has the same sign of contrast in all three regions. Therefore, we can conclude that MBM$_\mathrm{I}$ and MM possess the same polarization direction for a given \MoS{} stacking order, while MBM$_\mathrm{II}$ possesses the opposite one.

\smsub{Supplementary Note 6. Domain-wall depinning and spontaneous polarization switching}

Supplementary Fig.~\ref{supp:pinned-domain-wall} illustrates a possible mechanism for the spontaneous polarization switching observed in Fig.~\ref{fig:4}f,g. After the polarization is set to the down state by electrical poling and \(V_{\mathrm{B}}\) is returned to zero, a weak pinning site holds the domain wall in a bent configuration, leaving the measured region in the polarization-down (\(-P\)) state (Supplementary Fig.~\ref{supp:pinned-domain-wall}, left). Owing to the finite domain-wall energy per unit length, this configuration is energetically unfavorable compared with the configuration with a straight domain wall. Once the domain wall depins from the weak pinning site, it switches the measured region to the polarization-up (\(+P\)) state (Supplementary Fig.~\ref{supp:pinned-domain-wall}, right). This process accounts for the abrupt change in resistance in Fig.~\ref{fig:4}f and the sudden shift of the charge-neutrality peak in Fig.~\ref{fig:4}g. The preferential switching to the \(+P\) state could result from the asymmetric spatial arrangement of the pinning sites relative to the measured region.

\clearpage

\begin{figure}[htbp]
\centering
\widefig{\includegraphics{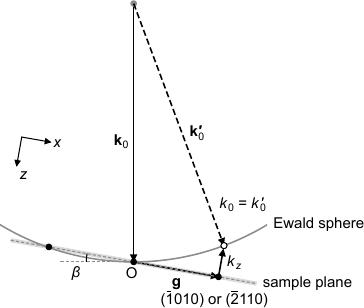}}
\caption{\textbf{Ewald sphere of a tilted sample.} Schematic in reciprocal space, not to scale. The sample plane is tilted by $\beta$ from the plane normal to the incident beam. $\mathbf{k}_0$ and $\mathbf{k}_0'$, incident and diffracted wave vectors, with the elastic scattering condition $k_0=k_0'$ on the Ewald sphere (gray arc). Filled circles, reciprocal-lattice points of the sample (($\bar{1}010$) as first-order, ($\bar{2}110$) as second-order Bragg reflection); $\mathbf{g}$, reciprocal-lattice vector of the Bragg reflection. Open circle, end point of $\mathbf{k}_0'$ on the Ewald sphere, displaced from $\mathbf{g}$ by $k_z$ along the sample normal $\hat{z}$.}
\label{supp:ewald}
\end{figure}

\clearpage

\begin{figure}[htbp]
\centering
\widefig{\includegraphics{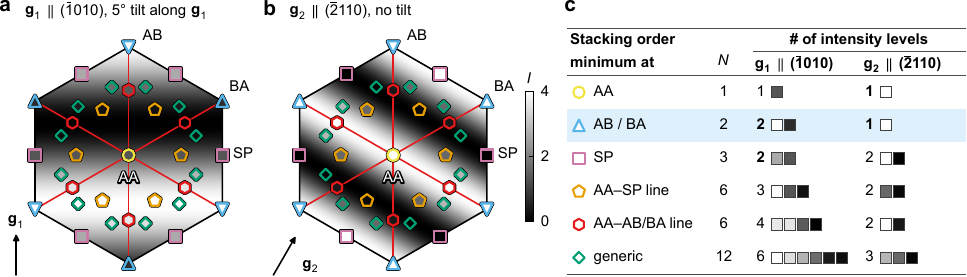}}
\caption{\textbf{Identifying the stacking order of MBM domains by DF-TEM intensity levels.} \textbf{a},\textbf{b}, DF-TEM intensity map ($I=4\cos^2[\tfrac{1}{2}(\mathbf{g}\cdot\mathbf{u}+k_zd)]$, in units of $\lvert F_0\rvert^2$) calculated over all the possible in-plane displacements $\mathbf{u}$ between the two \MoS{} layers, with AA at the center ($\mathbf{u}_{\mathrm{AA}}=0$), AB/BA at the corners ($\mathbf{u}_{\mathrm{AB,BA}}=\frac{1}{3}\langle\bar{1}010\rangle$), and saddle-point stacking (SP, $\mathbf{u}_\mathrm{SP}=\frac{1}{6}\langle\bar2110\rangle$) at the edge midpoints.
The maps are calculated for MBM ($d=9.5$\,\AA{}) with $\mathbf{g}_1\parallel(\bar{1}010)$ at $5\degr{}$ tilt (\textbf{a}) and with $\mathbf{g}_2\parallel(\bar{2}110)$ at zero tilt (\textbf{b}). Here, the curvature of the Ewald sphere is neglected for simplicity, so that $\lvert k_z\rvert=g\tan\beta$ for a tilt $\beta$ along $\mathbf{g}$ and $k_z=0$ without tilt. 
Red lines mark the vertical mirror planes, which exist when the monolayer hBN is aligned with \MoS{}. Symbols mark the symmetry-distinct classes of stacking order. 
\textbf{c}, The degeneracy $N$ (number of symmetry-equivalent stackings) and the number of distinct values of $I$ among them in \textbf{a} and \textbf{b}. Only AB/BA stacking yields two intensity levels in \textbf{a} and one in \textbf{b}, and is consistent with our experiment.}
\label{supp:stacking-order}
\end{figure}

\clearpage

\begin{figure}[htbp]
\centering
\widefig{\includegraphics{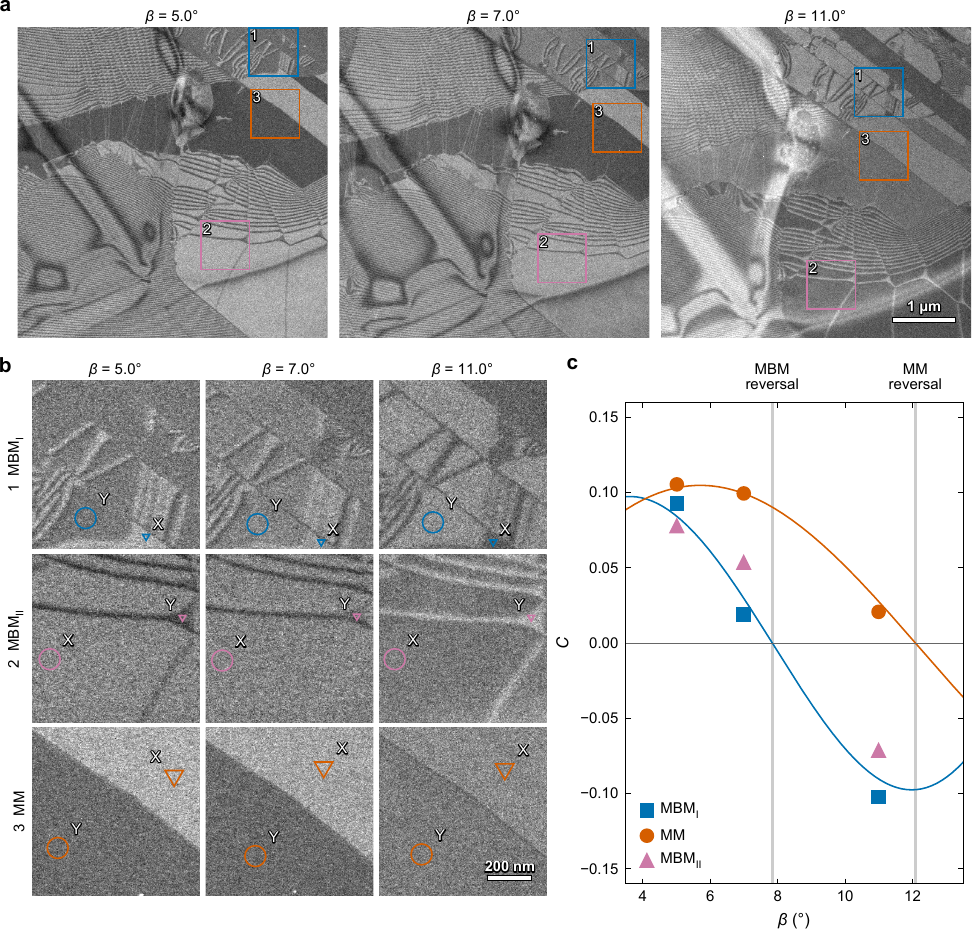}}
\caption{\textbf{Change of dark-field contrast of device T3 under tilting.} \textbf{a}, First-order DF-TEM frames of device T3 at $V=-15$\,V at $\beta=5.0$, 7.0 and 11.0\degr{}, with the regions enlarged in \textbf{b}: 1, MBM$_\mathrm{I}$, 2, MBM$_\mathrm{II}$, 3, the MM region. \textbf{b}, X and Y are the regions of the two different stacking domains, where we took the contrast. \textbf{c}, Contrast $C=(I_\mathrm{X}-I_\mathrm{Y})/(I_\mathrm{X}+I_\mathrm{Y})$ of the two domains of each region plotted against $\beta$. Curves show the contrast calculated from equation~(\ref{eqS3}) of Supplementary Note~1 using $d=9.5$\,\AA{} (MBM) and $6.2$\,\AA{} (MM), with the background $I_\mathrm{b}$ fitted to the experimental data.
}
\label{supp:tilt-contrast}
\end{figure}

\clearpage
\begin{figure}[htbp]
\centering
\includegraphics{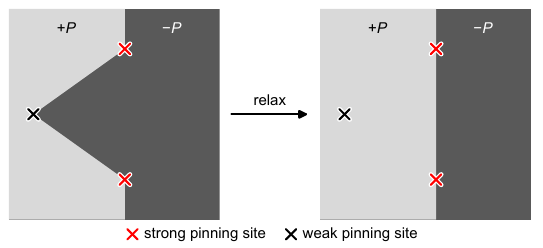}
\caption{\textbf{Domain-wall depinning during spontaneous switching.} Schematic illustration of a possible mechanism for the spontaneous polarization switching observed in Fig.~\ref{fig:4}f,g. The schematic does not necessarily reflect the actual domain configuration of the device. Left, after electrical poling into the polarization-down state and returning \(V_{\mathrm{B}}\) to zero, the domain wall remains pinned in a bent configuration by two strong pinning sites (red crosses) and a weak pinning site (black cross). The strong pinning sites may correspond to topologically protected AA-stacking regions or interfacial bubbles. Right, upon depinning from the weak pinning site, the domain wall relaxes into a shorter, energetically favorable configuration while remaining anchored at the strong pinning sites.}
\label{supp:pinned-domain-wall}
\end{figure}

\fi 
\end{document}